\documentclass[prd,preprintnumbers,twocolumn,eqsecnum,floatfix,nofootinbib,a4paper,superscriptaddress]{revtex4-1}
\usepackage{color}
\usepackage{calc}
\usepackage{amsmath,amssymb,graphicx}
\usepackage{tabularx,ragged2e,siunitx}
\usepackage{amssymb,amsmath}
\usepackage{mathtools}
\usepackage{tensor}
\usepackage{bm}
\usepackage{float}
\usepackage{microtype}
\usepackage{booktabs}
\usepackage{times}
\usepackage[varg]{txfonts}
\usepackage[colorlinks, pdfborder={0 0 0}]{hyperref}
\usepackage{subfigure}
\definecolor{LinkColor}{rgb}{0.75, 0, 0}
\definecolor{CiteColor}{rgb}{0, 0.5, 0.5}
\definecolor{UrlColor}{rgb}{0, 0, 0.75}
\hypersetup{linkcolor=LinkColor}
\hypersetup{citecolor=CiteColor}
\hypersetup{urlcolor=UrlColor}
\allowdisplaybreaks
\usepackage[utf8]{inputenc}
\usepackage{ulem}
\usepackage{hyperref}
\usepackage[nolist]{acronym}
\usepackage{tikz}
\usepackage{textcomp}
\usepackage[export]{adjustbox}
\usepackage{url}
\usepackage{float}
\usepackage{makecell}

\newcommand{\zs}{z_s}
\newcommand{\zl}{z_{\ell}}

\newcommand{\mwdm}{m_{\wdm}}

\newcommand{\tobs}{T_{\mathrm{obs}}}
\newcommand{\wdm}{\textsc{wdm}}

\usetikzlibrary{arrows,shapes,trees,decorations.pathreplacing}
\usepackage{aas_macros}
\usepackage{diagbox}

\allowdisplaybreaks

\begin{document}

\title{Probing dark matter using gravitational-wave strong lensing: Characterisation of systematic errors}

\author{Souvik Jana}
\affiliation{International Centre for Theoretical Sciences, Tata Institute of Fundamental Research, Bangalore 560089, India}
\affiliation{Department of Physics, The Chinese University of Hong Kong, Shatin, NT, Hong Kong}

\author{Koustav N. Maity}
\affiliation{International Centre for Theoretical Sciences, Tata Institute of Fundamental Research, Bangalore 560089, India}

\author{Shasvath J.  Kapadia}
\affiliation{The Inter-University Centre for Astronomy and Astrophysics, Post Bag 4, Ganeshkhind, Pune 411007, India}
\affiliation{International Centre for Theoretical Sciences, Tata Institute of Fundamental Research, Bangalore 560089, India}

\author{Tejaswi Venumadhav}
\affiliation{Department of Physics, University of California at Santa Barbara, Santa Barbara, CA 93106, USA}
\affiliation{International Centre for Theoretical Sciences, Tata Institute of Fundamental Research, Bangalore 560089, India}

\author{Parameswaran Ajith}
\affiliation{International Centre for Theoretical Sciences, Tata Institute of Fundamental Research, Bangalore 560089, India}

\begin{abstract}
Strongly lensed gravitational-wave (GW) events could probe the nature of dark matter through their abundance and time-delay distribution. In previous work~\cite{Jana2024_wdm}, we showed that next-generation ground-based detectors could place stringent constraints on the mass of thermal-relic warm dark matter~(WDM). Here, we investigate the principal systematic uncertainties affecting this inference. The forecasted bounds vary moderately across plausible source-population models, while statistical uncertainty in reconstructing the source redshift distribution has little effect. An incorrect halo mass function (HMF) can bias the inferred WDM mass, but Bayesian model selection can identify the correct HMF if it is included among the candidate models. Our fiducial mapping from halo masses to lens properties yields optimistic constraints, with two alternative prescriptions from the literature weakening the bounds by up to a factor of $\sim 1.6$. The bounds also weaken as the minimum halo mass included in the analysis increases. Contamination of the lensed-event catalogue by unlensed event pairs weakens the constraints, but consistent modelling allows the WDM mass to be recovered without appreciable bias. We also investigate WDM-dependent central cores using a nonsingular isothermal lens model. Within this prescription, the cores enhance the distinction between WDM and cold dark matter. We find no appreciable degeneracy between the WDM mass and the cosmological parameters. Overall, our results demonstrate that strongly lensed GWs can provide a robust and complementary probe of small-scale structure and the nature of dark matter, provided uncertainties in the lens population and event classification are properly incorporated.
\end{abstract}

\maketitle

\section{Introduction}\label{sec:introduction}

The $\Lambda$ cold dark matter ($\Lambda$CDM) model provides a remarkably successful description of the Universe on cosmological scales, from the anisotropies of the cosmic microwave background to the formation of large-scale structure. On galactic and sub-galactic scales, however, its predictions are more difficult to test. Early collisionless simulations predicted many more subhaloes around Milky-Way-sized galaxies than the number of known satellites of the Milky Way (the ``missing-satellite problem''), steep central density cusps in low-mass haloes where observations of some dwarf galaxies favour cores (the ``core-cusp problem''), and the discrepancy between the inner densities of massive subhaloes and the lower densities inferred from the stellar kinematics of the Milky Way's bright dwarf spheroidal satellites (the ``too-big-to-fail problem'')~\cite{Kauffmann_1993,Klypin_1999,Moore_1999a,de_Blok_2010,Boylan_too_big_to_fail_2011,Boylan_2012,Bullock_2017}. The interpretation of these discrepancies has changed substantially. Completeness corrections to satellite surveys, the discovery of ultrafaint galaxies, and simulations incorporating reionization, stellar feedback, and tidal disruption may have resolved the original missing-satellites problem formulated in terms of galaxy counts~\cite{Kim:2017iwr}. Baryonic processes can also lower the central densities of dwarf galaxies and subhaloes. Thus, these observations should not be regarded as established failures of $\Lambda$CDM. 

The small-scale structure of the Universe has motivated a broad class of alternatives to collisionless cold dark matter (CDM). Warm dark matter (WDM), whose non-negligible primordial velocity dispersion suppresses density perturbations below its free-streaming scale, predicts a reduced abundance of low-mass haloes~\cite{Bode_2001,Schneider_2012,BOYARSKY20191}. Self-interacting dark matter can redistribute energy within haloes and produce shallower central density profiles~\cite{Spergel_2000,Rocha_2013,Tulin_2018}, while the wave-like behaviour of ultralight or fuzzy dark matter suppresses structure below its characteristic de Broglie scale~\cite{Hu_2000,Hui_2017}. These models are motivated not only by possible small-scale tensions. More fundamentally, despite extensive laboratory searches and indirect astrophysical searches, there is still no compelling non-gravitational detection of a dark-matter particle. The microscopic nature of dark matter therefore remains unknown, motivating the exploration of alternative theoretical models.

Existing electromagnetic observations already constrain departures from CDM by probing the abundance of low-mass dark-matter haloes. Milky Way satellite galaxies probe the halo mass function (HMF) over $\sim 10^{8}$--$10^{10}\,M_\odot$, while perturbations of dynamically cold stellar streams extend this sensitivity down to $\sim10^{6}\,M_\odot$~\cite{Grillmair_2006,Price-Whelan_2019,Banik_2018,Banik_2021}. Satellite counts constrain the mass of a thermal-relic WDM particle to $\mwdm\gtrsim6\,\mathrm{keV}$, while a joint analysis of the GD-1 and Palomar~5 streams yields $\mwdm>3.6\,\mathrm{keV}$. Combining the two probes strengthens the bound to $\mwdm>6.2\,\mathrm{keV}$~\cite{Banik_2021,Nadler_2021}.

At higher redshifts, the Lyman-$\alpha$ forest probes the matter power spectrum on comoving scales affected by dark-matter free streaming. Current analyses obtain $\mwdm\gtrsim3$--$6\,\mathrm{keV}$, with the precise limit depending on the modelling of the thermal and reionization histories of the intergalactic medium~\cite{Viel_2013a,markovic_viel_2014,Yeche_2017,Villasenor_2023,Chatterjee_2023}. Strongly lensed quasars and galaxies provide a complementary probe at cosmological distances: subhaloes within the main deflector and low-mass haloes along the line of sight perturb image flux ratios, positions, and extended arcs, providing sensitivity to halo masses as low as $\sim10^{6}$--$10^{7}\,M_\odot$~\cite{Hsueh_2019,Gilman_2019,vegetti_2023}. An analysis of James Webb Space Telescope (JWST) flux ratios from multiply imaged quasars obtained $\mwdm>6.1\,\mathrm{keV}$~\cite{Keeley_2024}. A subsequent analysis that jointly reconstructs the quasar flux ratios and extended lensed arcs finds $\mwdm>6.5$--$7.4\,\mathrm{keV}$, depending on the theoretical priors~\cite{Gilman_2026}. Joint analyses combining lensing, satellite counts, and the Lyman-$\alpha$ forest yield constraints of a similar order~\cite{Enzi_2021}. These bounds are powerful, but remain sensitive to the modelling of the galaxy-halo connection, the Galactic potential and its baryonic structures, the thermal history of the intergalactic medium, lens mass distributions, subhalo tidal evolution, and observational selection effects.

The observational reach of these methods will expand substantially over the coming decade. The Vera C.\ Rubin Observatory, Euclid, and the Nancy Grace Roman Space Telescope are expected to increase the number of known strong lenses by orders of magnitude, enabling population-level measurements of low-mass haloes through flux-ratio anomalies and perturbations of extended arcs~\cite{lsst_science_2009,Ivezi_2019lsst,Euclid_2011,Roman}. Continued high-resolution observations with JWST will improve measurements of compact emission regions in lensed quasars, while Gaia and deep imaging surveys will discover new stellar streams and ultrafaint satellite galaxies. Larger samples of high-redshift quasar spectra, together with improved hydrodynamical simulations, should further sharpen Lyman-$\alpha$ constraints. Combining these observations will extend the range of halo masses and redshifts accessible to electromagnetic probes. It will also help disentangle dark matter physics from baryonic and instrumental systematics.

Gravitational-wave (GW) astronomy offers a new and complementary route to the dark sector. Since the first direct detection in 2015, the LIGO-Virgo-KAGRA (LVK) network has observed $\sim 400$ compact-binary mergers~\cite{GWTC5}. Planned upgrades to the current observatories are expected to increase the detection rate to several thousand mergers per year, yielding tens of thousands of observations over the next decade~\cite{Asharp}. The proposed next-generation observatories Cosmic Explorer and the Einstein Telescope will probe stellar-mass compact binaries over most of the observable Universe and could detect millions of mergers over their operating lifetimes~\cite{CE,ET,HallEvans3G}. These rapidly growing catalogues will transform compact-object astrophysics, cosmology, and tests of fundamental physics, while creating qualitatively new opportunities to study dark matter using gravitational interactions alone.

Several such GW probes of dark matter have been proposed. A dense dark-matter distribution surrounding a compact object can alter the binary dynamics through dynamical friction, accretion, or changes to the gravitational potential, producing a cumulative phase shift in the emitted waveform~\cite{Barausse,Bertone_2019,Bradley_2020,kadota2023}. Ultralight bosons can form superradiant clouds around rotating black holes, changing their mass and spin distributions and generating continuous GWs~\cite{Arvanitaki_2011,Arvanitaki_2015,Brito_2015,Brito_2017,Baryakhtar_2017}. Oscillating ultralight fields may also produce correlated timing residuals in pulsar timing arrays~\cite{Porayoko_2018}. Searches for compact dark-matter objects~\cite{LVC_sub_solar_mass_searches} and dark-matter-induced modifications to neutron stars~\cite{transmutted_NS_papers} provide additional possibilities. These methods probe particle properties and dark-matter distributions in regimes that are largely inaccessible to conventional electromagnetic observations.

Gravitational lensing of GWs provides a distinct probe of the intervening dark-matter population. When a compact-binary merger is strongly lensed by a foreground galaxy, group, or cluster, multiple images of the same GW signal arrive with different magnifications, phases, and time delays~\cite{Schneider_book}. Although only a small fraction ($\sim0.1$--$0.5\%$) of detectable mergers is expected to be strongly lensed~\cite{Maity_WDM_nearfuture},  the enormous catalogues anticipated from future detectors could contain hundreds to thousands of such systems~\cite{Oguri_2018,haris2018,Wierda_2021,Yang_2021,Xu_2022,wempe2022lensing,Smith_2023,Jana_2023cosmo,gupta2024characterizing,Maity_WDM_nearfuture,Barsode:2025agk}. The detectable lensing fraction and the distribution of time delays depend on the abundance and mass distribution of the lenses. In particular, dark matter models that suppress the low-mass halo population predict fewer lensed events and a depletion of the short-time-delay end of the distribution. Our earlier work~\cite{Jana2024_wdm} showed that these observables can be used to constrain WDM and fuzzy dark matter models. It showed that strongly lensed GWs observed with next-generation (XG) detectors could probe substantially smaller free-streaming scales than current electromagnetic measurements.

In this paper, we investigate some of the systematic uncertainties that affect the inference of the WDM particle mass. We simulate populations of binary black hole (BBH) mergers and intervening lenses, and perform a Bayesian population analysis combining two complementary observables: the number of strongly lensed events and the distribution of lensing time delays.  We then quantify the sensitivity of these constraints to uncertainties in the source and lens populations, the assumed lens density profile, and the identification of lensed events, and discuss strategies for mitigating the resulting biases.

The remainder of the paper is organised as follows. In Sec.~\ref{sec:WDM-HMF}, we review the WDM free-streaming scale and define the HMF in WDM cosmologies.  Section~\ref{sec:Lens-model} introduces the lens models used in our analysis. In Sec.~\ref{sec:lambda-p-deltat-calc}, we calculate the detectable lensing fraction and the time-delay distributions for different values of $\mwdm$. Section~\ref{sec:bayesian_inf_mwdm} presents the likelihoods used to infer $\mwdm$ from these observables. In Sec.~\ref{sec:syst-errors-DM}, we investigate systematic uncertainties associated with the source and lens populations, lens misidentification, and the presence of central cores in the lenses, and assess possible mitigation strategies. We summarise our conclusions in Sec.~\ref{sec:conclusion}.

\section{Warm dark matter and the halo mass function}
\label{sec:WDM-HMF}

Unlike CDM, WDM particles have a non-negligible primordial velocity dispersion. Before becoming non-relativistic, they propagate out of overdense regions and erase density perturbations on scales smaller than the distance they travel. The corresponding comoving free-streaming length may be written schematically as 
\begin{equation}
\lambda_{\rm FS}(t)=\int_0^t \frac{v(t')}{a(t')}\,dt', 
\end{equation}
where $v$ is the particle velocity and $a$ is the scale factor. For a thermal relic constituting all of the dark matter, a useful estimate is $\lambda_{\rm FS}\simeq0.1\,(\mwdm/\mathrm{keV})^{-4/3}\,\mathrm{Mpc}$, up to a weak dependence on the cosmological parameters and the precise definition of the cutoff scale~\cite{Thanu_1993,Bode_2001}. Thus, a $3\,\mathrm{keV}$ particle has a free-streaming length of $\sim 20-30\,\mathrm{kpc}$. Lighter WDM particles remain relativistic for longer and therefore have a larger free-streaming length, producing a stronger suppression of small-scale structure. Throughout this work, $\mwdm$ denotes the mass of a thermal-relic WDM particle. The relation between particle mass and free-streaming scale differs for nonthermal production mechanisms.

The suppression of the linear matter power spectrum is conventionally described by the transfer function $T(k)\equiv[P_{\rm WDM}(k)/P_{\rm CDM}(k)]^{1/2}$, obtained by fitting results from Einstein-Boltzmann calculations using WDM and CDM models. We adopt the fitting function of Ref.~\cite{Viel_2005}, whose original form was introduced in Refs.~\cite{Bode_2001,Hansen:2001zv}:
\begin{equation}\label{transfer-wdm}
T(k)=\left[1+(\alpha k)^{2\mu}\right]^{-5/\mu},
\end{equation}
where $\mu=1.12$ and
\begin{equation}
\alpha=0.049\left(\frac{\mwdm}{\mathrm{keV}}\right)^{-1.11}\left(\frac{\Omega_{\rm WDM}}{0.25}\right)^{0.11}\left(\frac{h}{0.7}\right)^{1.22}h^{-1}\,\mathrm{Mpc}.
\end{equation}
A useful measure of the cutoff is the half-mode wavenumber $k_{\rm hm}$, defined here by $T(k_{\rm hm})=1/2$, and the corresponding half-mode mass,
\begin{equation}
k_{\rm hm}=\frac{1}{\alpha}\left(2^{\mu/5}-1\right)^{1/(2\mu)},\qquad M_{\rm hm}=\frac{4\pi}{3}\bar{\rho}_{m}\left(\frac{\pi}{k_{\rm hm}}\right)^3,
\end{equation}

\begin{figure}[tbh]
	\centering
	\includegraphics[width=\columnwidth]{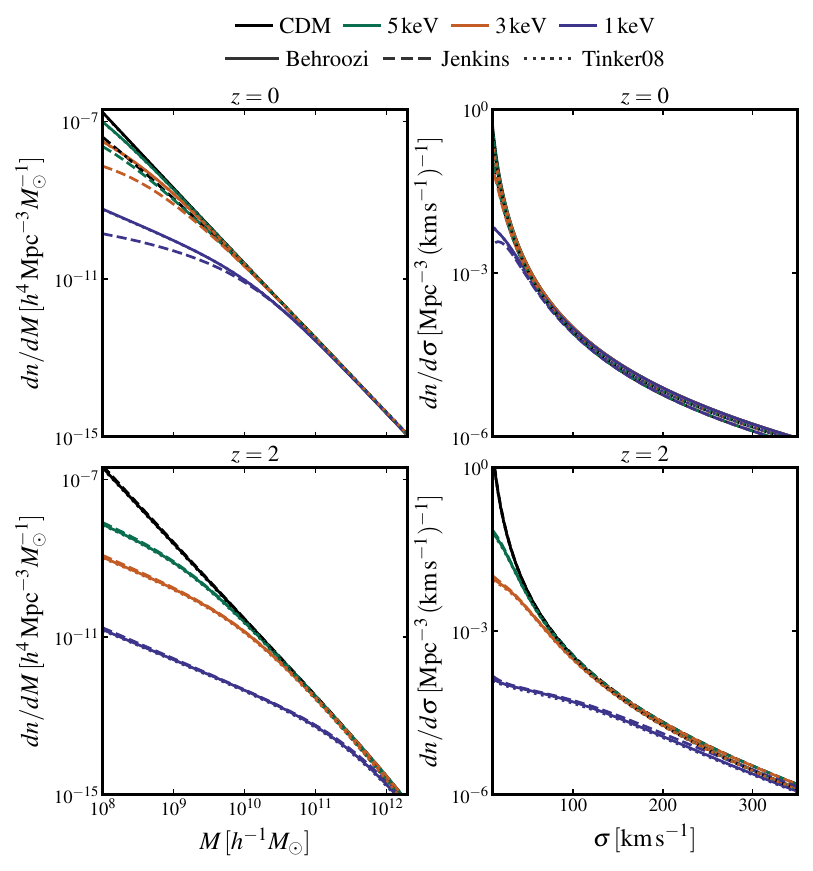}
	\caption[Halo mass function and velocity dispersion in WDM]{Halo mass function (left) and velocity-dispersion distribution (right) for CDM and thermal-relic WDM. Colour denotes the dark-matter model and line style the halo mass function: solid, dashed, and dotted curves are Behroozi, Jenkins, and Tinker08. Behroozi and Tinker08 models have very high overlap. The top row corresponds to $z=0$ and the bottom row to $z=2$.}
	\label{fig:hmf-sigma}
\end{figure}

where $\bar{\rho}_{m}$ is the mean comoving matter density. The abundance of haloes is strongly suppressed below $M_{\rm hm}$, with smaller values of $\mwdm$ corresponding to larger values of $M_{\rm hm}$. 

We model this suppression using the fitting formula of Ref.~\cite{Schneider_2012},
\begin{equation}\label{scale-to-wdm}
\frac{dn_{\rm WDM}/dM}{dn_{\rm CDM}/dM}=\left(1+\frac{M_{\rm hm}(\mwdm)}{M}\right)^{-\beta},
\end{equation}
where $n$ denotes the comoving number density of haloes, and $\beta=1.16$ is obtained from numerical fits to WDM and CDM simulations. For the fiducial CDM HMF, we use the Behroozi prescription~\cite{Behroozi_2013} implemented in \textsc{HMFcalc}~\cite{hmfcalc}. In addition, we use the Jenkins~\cite{Jenkins_2001} and Tinker~\cite{Tinker_2008} prescriptions to assess systematic uncertainties associated with the choice of HMF model. 

The resulting WDM HMF determines the abundance of dark-matter haloes hosting galaxies and clusters that can strongly lens GWs (see Fig.~\ref{fig:hmf-sigma}). Strong lensing produces multiple ``images'' (signal copies) with different magnifications and arrival times. Since lower-mass haloes preferentially produce shorter lensing time delays, the suppression of the HMF below $M_{\rm hm}$ suppresses the short-delay end of the time-delay distribution (see Fig.~\ref{fig:time_del_dist}).  This is the signature that we aim to identify in future observations. 

We adopt the singular isothermal sphere (SIS) as our fiducial lens model. The SIS provides a simple approximation to the total (dark matter and baryons) mass profiles of massive early-type lens galaxies, whose mean density slope over the strong-lensing region is observed to be close to isothermal~\cite{Shajib_2021,Shajib2024}. We apply this approximation across the lens population to obtain a tractable mapping between halo mass and lensing observables. In Sec.~\ref{sec:core}, we assess the effect of assuming this simple lens model on our forecasts. 

We relate the halo mass $M$ (i.e., the total gravitating mass enclosed within the corresponding halo radius) to the one-dimensional velocity dispersion $\sigma$ by assuming a spherical virialised halo of radius $R$ and mean enclosed density $\bar{\rho}$~\cite{Jana_2023cosmo,Jana_2024_cosmo}:
\begin{equation}\label{eq:HMtosigma}
\sigma\simeq\sqrt{\frac{GM}{R}},~ M=\frac{4\pi}{3}R^3\bar{\rho}  \implies \frac{dM}{d\sigma} = \frac{3M}{\sigma}
\end{equation}
Together with the HMF, this relation determines the abundance of lenses as a function of $\sigma$ and redshift: 
\begin{equation}\label{dn-dsigma}
\frac{dn_{\rm WDM}}{d\sigma}(\zl) = \frac{dn_{\rm WDM}}{dM}(\zl) \, \frac{dM}{d\sigma}.
\end{equation}
We use this distribution to compute the strong-lensing cross-sections and time delays. This is a simple prescription for mapping $M$ to $\sigma$. In Sec.~\ref{sec:mass-sigma}, we investigate alternative mappings and estimate the systematic uncertainty associated with our fiducial prescription. 

\section{Lens models}
\label{sec:Lens-model}

\begin{figure}[tbh]
\includegraphics[width=0.95\columnwidth]{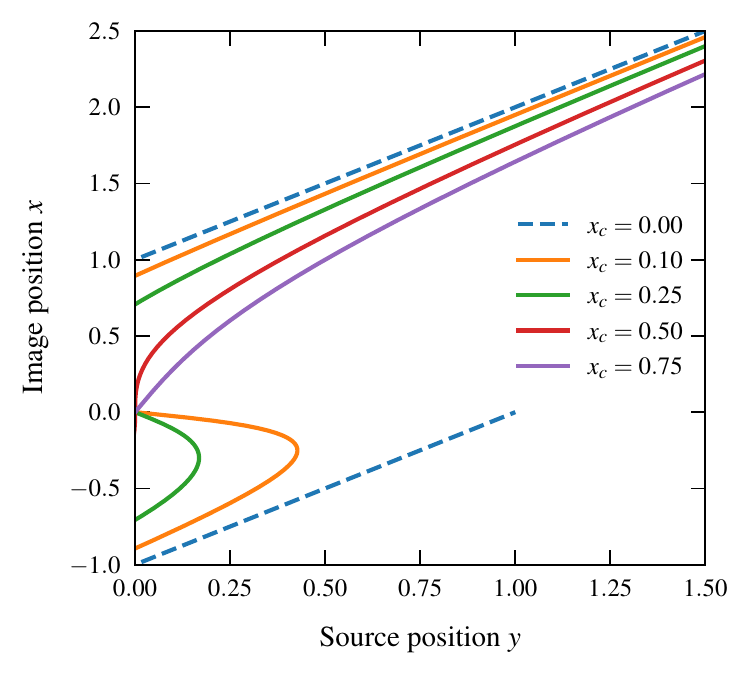}
\caption{Image positions $x$ for an nonsingular isothermal sphere (NIS) lens as a function of source position $y$, for different dimensionless core radii $x_c$. The singular isothermal sphere (SIS) lens ($x_c=0$) exhibits two solutions when $y<1$. For NIS lenses with $x_c<0.5$, there exist three solutions when the source position $y$ lies within the radial caustic $y_r$, defined where $dy/dx=0$. Lenses with $x_c>0.5$ have only a single solution, regardless of source position.}
\label{fig:NIS-lens}
\end{figure}

The SIS (three-dimensional) density profile is~\cite{Binny_Tremaine_1987,Schneider_book}
\begin{equation}
\rho(r)=\frac{\sigma^2}{2\pi G r^2}.
\end{equation}
For a lens at redshift $z_\ell$ and a source at redshift $z_s$, the Einstein radius in the lens plane is
\begin{equation}\label{eqn:Einstein_rad_SIS}
\xi_0=4\pi\left(\frac{\sigma}{c}\right)^2\frac{D_LD_{LS}}{D_S},
\end{equation}
where $D_L$, $D_S$, and $D_{LS}$ are angular-diameter distances to the lens, to the source, and between the lens and the source, respectively. In terms of the dimensionless image and source positions, $x=\xi/\xi_0$ and $y=\eta/\eta_0$, the lens equation for the SIS is
\begin{equation}\label{eqn:lens-equation-SIS}
y=x-\frac{x}{|x|}.
\end{equation}
A source with $0<y<1$ produces two images, whereas a source with $y>1$ produces only one. The difference between the Fermat potentials at the two image positions is $\Delta \phi = 2 y$. Hence, the time delay between the two images is 
\begin{equation}\label{eqn:dt-SIS}
\Delta t=\frac{1+z_\ell}{c}\left[4\pi\left(\frac{\sigma}{c}\right)^2\right]^2\frac{D_LD_{LS}}{D_S}\,2y.
\end{equation}
Thus, $\Delta t\propto\sigma^4$: lower-mass lenses preferentially produce shorter time delays, making the low-$\Delta t$ population particularly sensitive to the suppression of low-mass haloes in the WDM model.

The SIS neglects possible departures from an isothermal cusp near the lens centre. To estimate the resulting systematic uncertainty, we also consider the nonsingular isothermal sphere (NIS) profile~\cite{Kormann_1994}. In this model, the central cusp is replaced by a core of radius $r_c$, giving the density profile
\begin{equation}
\rho(r)=\frac{\sigma^2}{2\pi G(r^2+r_c^2)}.
\end{equation}
The lens equation for the NIS lens is~\cite{Kormann_1994}
\begin{equation}\label{eqn:lens-equation-NIS}
y=x-\frac{\sqrt{x^2+x_c^2}-x_c}{x}, 
\end{equation}
where $x_c \equiv r_c/\xi_0$ is the dimensionless core size. For $x_c<1/2$, the lens can produce three images when the source lies inside the radial caustic $y_r$ (set by the condition $dy/dx = 0$), but the central image is typically highly demagnified. For $x_c\geq1/2$, the central surface density is insufficient to produce multiple images. A finite core reduces both the multiple-imaging cross-section and the separation of the two brightest images relative to the SIS lens (see~Fig.~\ref{fig:NIS-lens}).

To calculate the time-delay distribution efficiently, we approximate the Fermat-potential difference between the two brightest images as
\begin{equation}
\Delta\phi\simeq2 x_t y, 
\end{equation}
where $x_t  = \sqrt{1-2 x_c}$ is the radius of the tangential critical curve, obtained by setting $y = 0$ in the lens equation [Eq.~\eqref{eqn:lens-equation-NIS}].  This recovers the exact SIS result, $\Delta\phi=2y$, as $x_c\rightarrow0$. The corresponding NIS time delay is
\begin{equation}\label{eqn:dt-NIS}
\Delta t\simeq\frac{1+z_\ell}{c}\left[4\pi\left(\frac{\sigma}{c}\right)^2\right]^2\frac{D_LD_{LS}}{D_S}\,2x_ty.
\end{equation}
We have validated this approximation against numerical solutions obtained with \textsc{Lenstronomy}~\cite{birrer2018lenstronomy,Birrer2021}. With relative errors within a few percent, its accuracy is sufficient for calculating the population-level time-delay distributions considered here.

\section{Inference of the dark-matter mass}

\subsection{Expected number and time-delay distribution of lensed events}
\label{sec:lambda-p-deltat-calc}
We calculate the expected number of strongly lensed BBH mergers and their time-delay distribution as functions of $\mwdm^{-1}$. This parameterisation of the WDM mass is convenient because the CDM limit corresponds to $\mwdm^{-1}=0$. Our calculation follows the population framework developed in Ref.~\cite{Jana2024_wdm}, building on Refs.~\cite{Jana_2023cosmo,Jana_2024_cosmo}.

The differential optical depth towards a source at redshift $\zs$ is 
\begin{equation}\label{eq:differential-optical-depth}
\frac{d^2\tau}{dz_\ell\,d\sigma} (\zs, \mwdm^{-1}) = \frac{dn_{\rm WDM}}{d\sigma}(z_\ell, \mwdm^{-1}) ~ \frac{dV_c}{dz_\ell} ~ \left(\frac{\pi \xi_0^2\,y_{\rm max}^2}{4\pi D_L^2}\right),
\end{equation}
where ${dn_{\rm WDM}}/{d\sigma}$ is given by Eq.~\eqref{dn-dsigma}, and $dV_c/dz_\ell$ is the full-sky comoving volume element. The third term (in brackets) gives the fraction of the sky covered by one lens. Here, $y_{\rm max}=1$ for the SIS and $y_{\rm max}=y_r$ for the NIS, where $y_r$ is the radial-caustic radius in the dimensionless source plane, while $\xi_0$ is the Einstein radius, given by Eq.~\eqref{eqn:Einstein_rad_SIS}. Note that $\xi_0$ is a function of $\zs$, $\zl$ and $\sigma$. 

\begin{figure}[t]
\centering
\includegraphics[width=0.85\columnwidth]{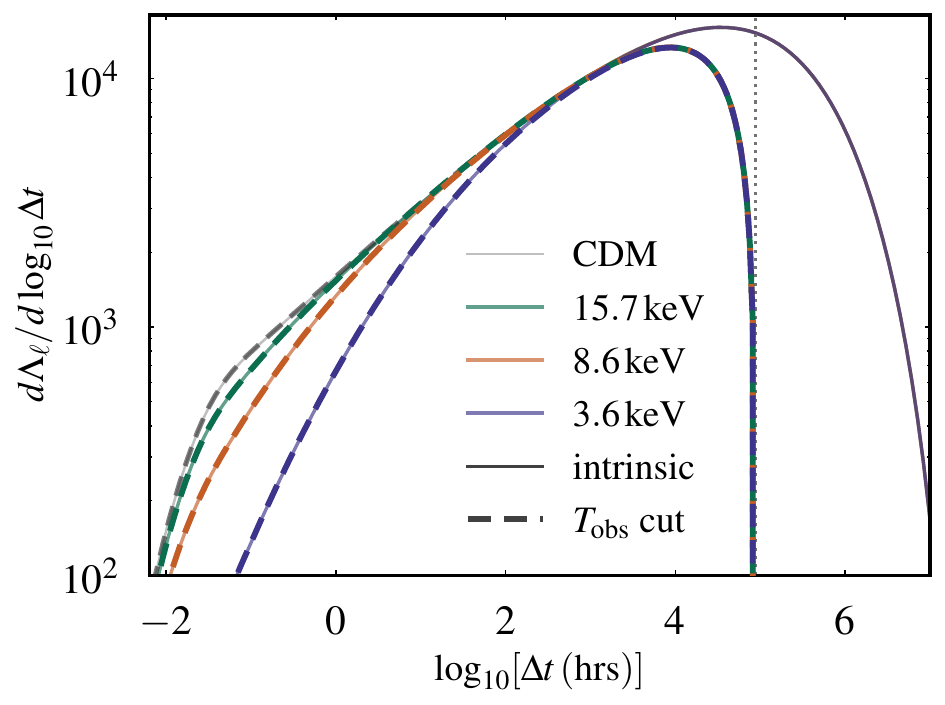}
\hfill
\caption{The strong-lensing time-delay distribution of the BBH events considered in this work. Solid lines show the intrinsic distribution, and dashed lines show the distribution after the $\tobs$ cut. The vertical dotted line marks $\tobs = 10\,\mathrm{yr}$.}
\label{fig:time_del_dist}
\end{figure}

The strong-lensing optical depth is obtained by integrating Eq.~\eqref{eq:differential-optical-depth} over the intervening lens population: 
\begin{equation}\label{eq:opt-depth-DM}
\tau(\zs, \mwdm^{-1}) = \int_0^{z_s}dz_\ell \int_{\sigma_{\rm min}}^{\sigma_{\rm max}}d\sigma\, \frac{d^2\tau}{dz_\ell\,d\sigma} (z_s, \mwdm^{-1}),
\end{equation}
and the strong-lensing probability is
\begin{equation}
P_\ell(z_s, \mwdm^{-1}) =1-\exp[-\tau(z_s, \mwdm^{-1})] \simeq\tau(z_s, \mwdm^{-1}),
\end{equation}
where the last approximation follows from $\tau\ll1$. 

If $R$ is the BBH merger rate, the expected number of lensed events during an observational period of $T_{\rm obs}$ is 
\begin{equation}\label{eq:expected-lensed-count}
\Lambda_\ell (\mwdm^{-1}) = R\,T_{\rm obs}\, \overline{P}_\ell(\mwdm^{-1}),
\end{equation}
where 
\begin{equation}\label{eq:mean-lensing-probability}
\overline{P}_\ell(\mwdm^{-1}) \simeq \int_0^{z_s^{\rm max}}dz_s\, \frac{dP}{dz_s}\, \tau(z_s, \mwdm^{-1}), 
\end{equation}
Here we have used $P_\ell\simeq\tau$, and $dP/dz_s$ denotes the normalised redshift distribution of detectable BBH mergers. 

We obtain the time-delay distribution of these lensed events (normalised to $\Lambda_\ell$) by marginalising over the source and lens parameters $\vec{\lambda}=\{z_s,z_\ell,\sigma,y\}$: 
\begin{align}\label{delta-t-integration}
\frac{d\Lambda_\ell}{d\Delta t}(\mwdm^{-1}) = R T_{\rm obs} \int_0^{z_s^{\rm max}}dz_s\,\frac{dP}{dz_s} ~ \times \nonumber \\
 \int_0^{z_s}dz_\ell \, \int_{\sigma_{\rm min}}^{\sigma_{\rm max}}d\sigma \frac{d^2\tau}{dz_\ell\,d\sigma}(z_s, \mwdm^{-1})\, \nonumber \\
\int_0^{y_{\rm max}}dy\, \frac{dP}{dy}\, \delta\!\left[\Delta t-\Delta t(\vec{\lambda})\right].
\end{align}
Above, $\Delta t(\vec{\lambda})$ is determined by the adopted SIS or NIS lens model [Eqs.~\eqref{eqn:dt-SIS} and \eqref{eqn:dt-NIS}]. Assuming that sources are uniformly distributed in area within the multiple-imaging cross-section,
\begin{equation}
\frac{dP}{dy}=\frac{2y}{y_{\rm max}^2}, \qquad 0<y<y_{\rm max}.
\end{equation}
The suppression of low-mass haloes in WDM cosmologies reduces the abundance of events with short time delays.

A finite observing period modifies both the number and the time-delay distribution of detectable lensed pairs. During a continuous observing interval of duration $T_{\rm obs}$, the fraction of pairs with delay $\Delta t$ for which both images arrive within the observing window is
\begin{equation}\label{eq:lens_sel_fun}
S^L(\Delta t) = \left(1-\frac{\Delta t}{T_{\rm obs}}\right) \Theta(T_{\rm obs}-\Delta t).
\end{equation}
The expected time-delay distribution of \emph{detectable} lensed pairs is
\begin{equation}\label{eq:obs-td-dist}
\frac{d\Lambda_\ell^\mathrm{det}}{d\Delta t} (\mwdm^{-1}) = \frac{d\Lambda_\ell}{d\Delta t} (\mwdm^{-1}) \, S^L(\Delta t).
\end{equation}
Here, the selection function $S^L$ accounts only for the finite observing window and assumes that all BBH mergers in the adopted source population are detectable. A more complete selection function that includes detector sensitivity, lensing magnification and gaps in the observing window is presented in Refs.~\cite{Maity:2025apt,Maity_WDM_nearfuture}. The total number of lensed events expected during the observing period is obtained by integrating Eq.~\eqref{eq:obs-td-dist}:
\begin{equation}\label{eqn:Lambda}
\Lambda_\ell^\mathrm{det}(\mwdm^{-1}) = \int_0^\infty d\Delta t\, \frac{d\Lambda_\ell^\mathrm{det}}{d\Delta t} (\mwdm^{-1}).
\end{equation}

The normalised time-delay distribution of detectable lensed events is 
\begin{equation}\label{eq:obs-td-dist-norm}
\frac{dP^\mathrm{det}}{d\Delta t} (\mwdm^{-1}) = \frac{1} {\Lambda_\ell^\mathrm{det}(\mwdm^{-1})} ~ \frac{d\Lambda_\ell^\mathrm{det}}{d\Delta t} (\mwdm^{-1}) .
\end{equation}

\subsection{Bayesian inference}
\label{sec:bayesian_inf_mwdm}

Suppose that $N_\ell$ distinct strongly lensed BBH mergers are identified during an observing period $T_{\rm obs}$, with measured time delays $\{\Delta t_i\}_{i=1}^{N_\ell}$. We infer $\mwdm^{-1}$ by combining the total number of detected lensed systems with their time-delay distribution. The joint likelihood is
\begin{equation}\label{eq:joint-likelihood}
p\!\left(N_\ell,\{\Delta t_i\}\mid\mwdm^{-1}\right) = p\!\left(N_\ell\mid\mwdm^{-1}\right) \prod_{i=1}^{N_\ell} \frac{dP^{\rm det}}{d\Delta t} \left(\Delta t_i\mid\mwdm^{-1}\right),
\end{equation}
where the time delays are treated as independent draws from the detected population, conditional on $N_\ell$. The number of detected lensed systems follows a Poisson distribution,
\begin{equation}\label{eq:poisson-likelihood}
p\!\left(N_\ell\mid\mwdm^{-1}\right) = \frac{\left[\Lambda_\ell^{\rm det}(\mwdm^{-1})\right]^{N_\ell} e^{-\Lambda_\ell^{\rm det}(\mwdm^{-1})} }{N_\ell!},
\end{equation}
where $\Lambda_\ell^{\rm det}$ and $dP^{\rm det}/d\Delta t$ are the expected number and normalised time-delay distribution of detectable lensed systems derived in Sec.~\ref{sec:lambda-p-deltat-calc}. In Eq.~\eqref{eq:joint-likelihood}, $\frac{dP^{\rm det}}{d\Delta t} (\Delta t_i\mid\mwdm^{-1})$ means $\frac{dP^{\rm det}}{d\Delta t}$ evaluated at $\Delta t_i$.  

We neglect measurement uncertainties in $\Delta t$, which are expected to be much smaller than the width of the population distribution. If necessary, these uncertainties can be included by marginalising over the true time delay for each event. The posterior distribution of $\mwdm^{-1}$ follows from Bayes' theorem:
\begin{equation}\label{eq:mwdm-posterior}
p\!\left(\mwdm^{-1}\mid N_\ell,\{\Delta t_i\}\right) \propto p\!\left(N_\ell,\{\Delta t_i\}\mid\mwdm^{-1}\right) \pi(\mwdm^{-1}),
\end{equation}
where $\pi(\mwdm^{-1})$ is the prior on the inverse WDM particle mass.

\section{Systematic uncertainties}
\label{sec:syst-errors-DM}

In this section, we assess the principal astrophysical and modelling uncertainties affecting the inference of $\mwdm$. We first examine the sensitivity of our forecasts to the assumed BBH redshift distribution (Sec.~\ref{sec:source1}) and to errors in its reconstruction from unlensed GW observations (Sec.~\ref{sec:source2}). We then consider uncertainties in HMF modelling (Sec.~\ref{sec:lens}), the prescription relating halo mass to the velocity dispersion of an SIS lens (Sec.~\ref{sec:mass-sigma}), and the adopted halo mass range (Sec.~\ref{sec:mass-range}). Next, we assess the effects of false identifications in the lensed-event catalogue (Sec.~\ref{sec:contamination-DM}) and the assumption of a singular lens model (Sec.~\ref{sec:core}). Finally, we investigate degeneracies between $\mwdm$ and cosmological parameters (Sec.~\ref{sec:cosmo-correlation}). Several of these uncertainties also arise in lensing cosmography and were discussed in~\cite{Jana_2024_cosmo}.

\subsection{Effect of BBH redshift distribution models}
\label{sec:source1}

\begin{figure}[tbh]
\includegraphics[height=1.63in]{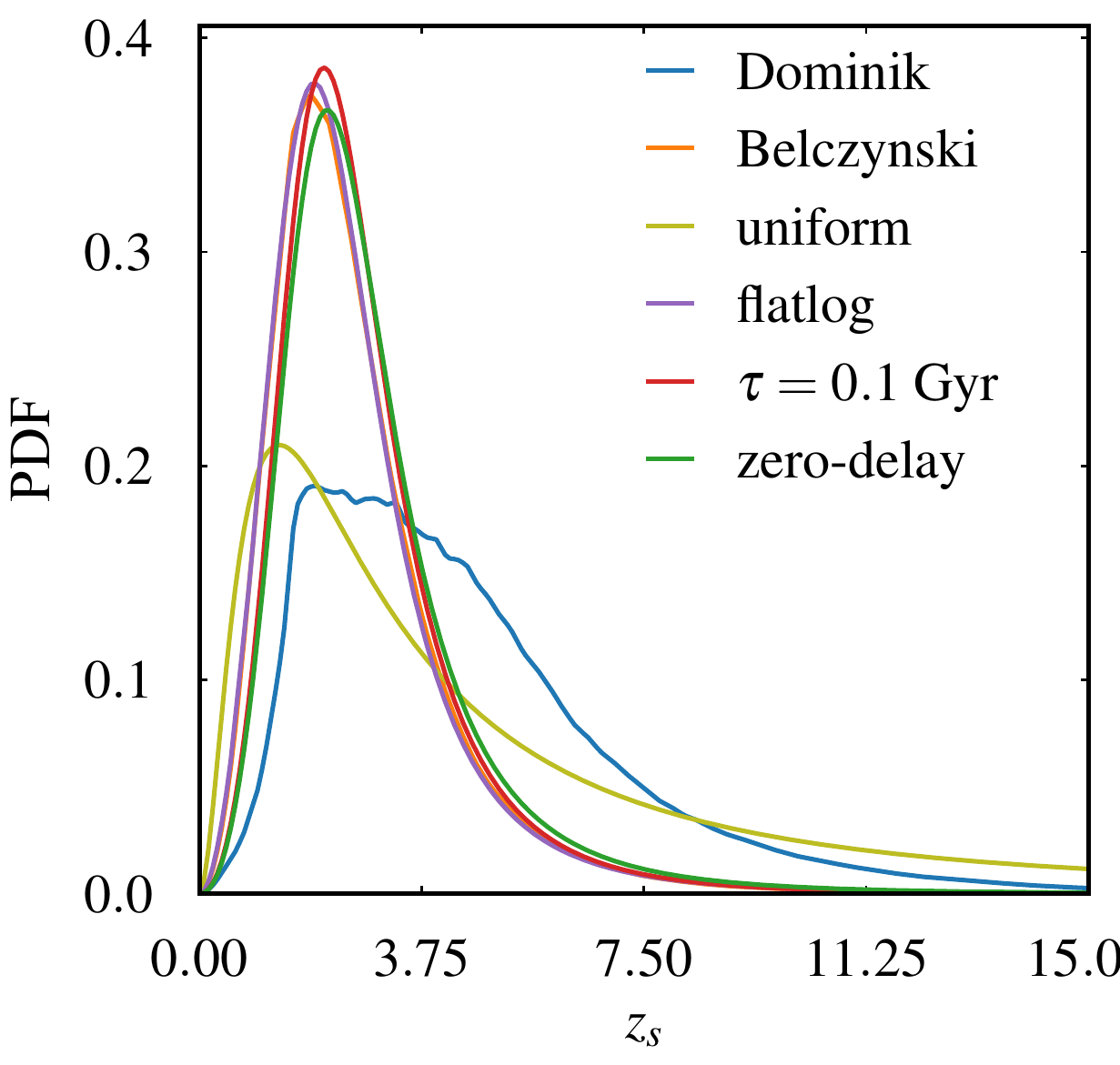}
\includegraphics[height=1.63in]{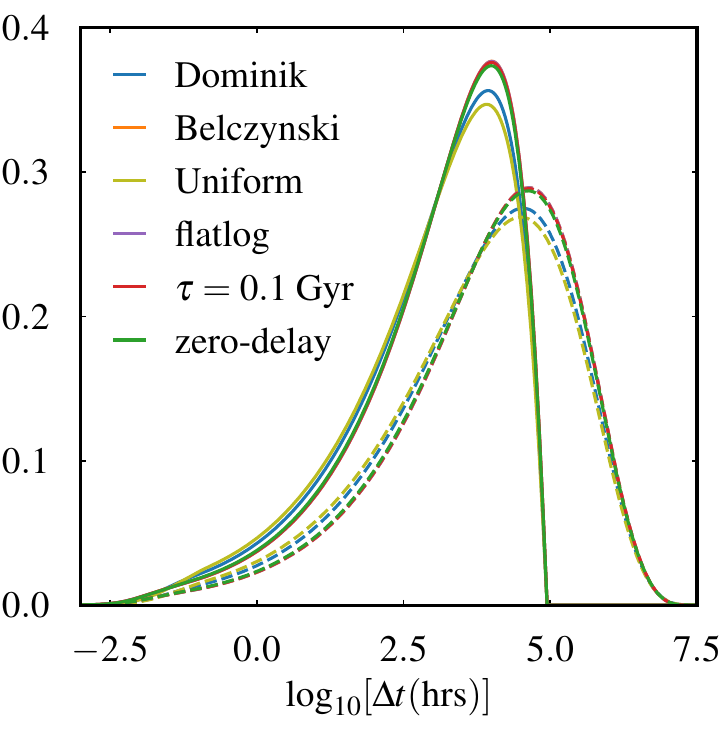}
\caption[Source-population models and their strong-lensing time-delay distributions]{\emph{Left:} Source redshift distributions from the Dominik~\cite{Dominik_2013} and Belczynski~\cite{Belczynski_2016a,Belczynski_2016nat} population-synthesis models, a merger rate uniform in comoving volume, and the Madau--Dickinson star-formation history~\cite{Madau_Dickinson_2014} with flat-log, exponential ($\tau=0.1\,\mathrm{Gyr}$), and zero delay-time distributions. \emph{Right:} Corresponding strong-lensing time-delay distributions.}
\label{fig:source-pop-tdist}
\end{figure}

\begin{figure}[h]
\includegraphics[height=1.58in]{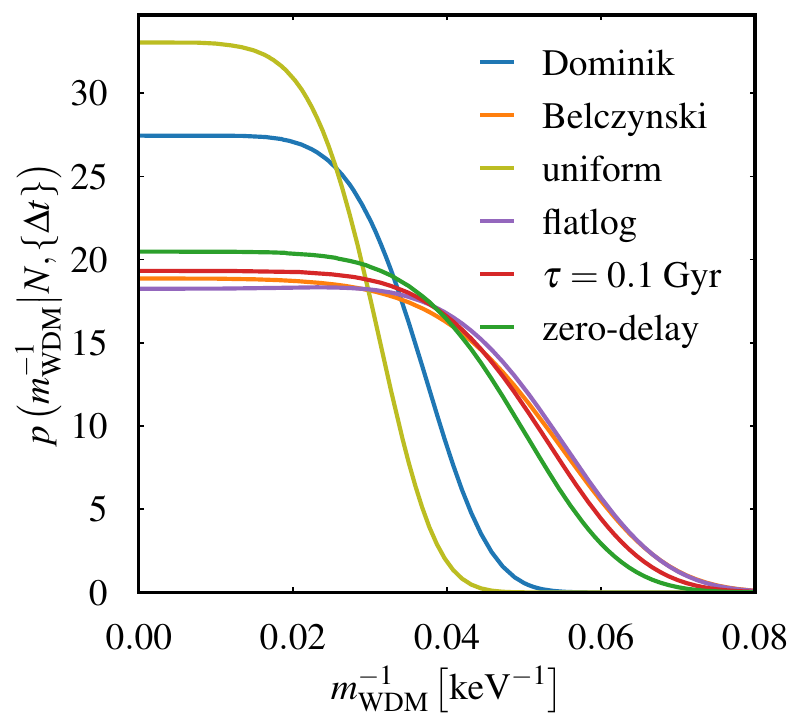}
\hfill
\includegraphics[height=1.58in]{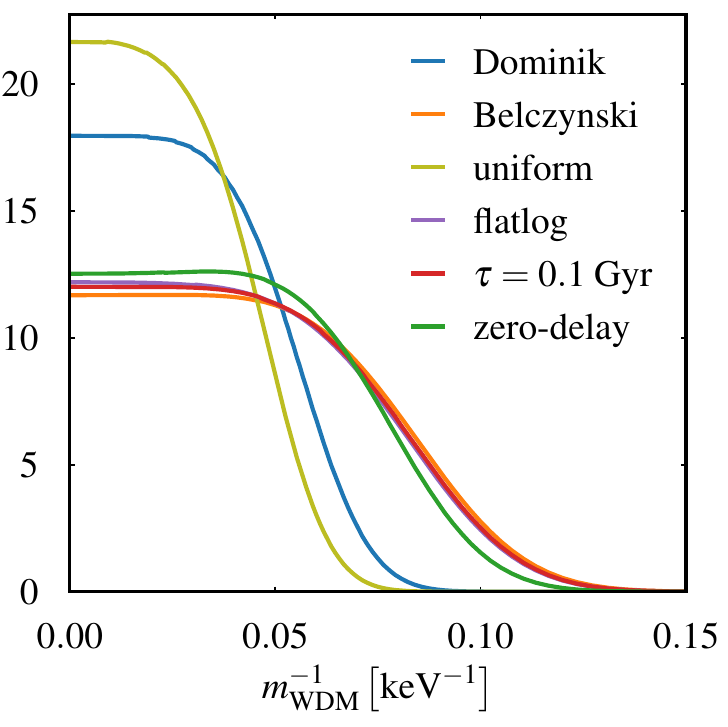}
\caption[Posterior distributions of $\mwdm^{-1}$ for different source models]{Posterior distributions of $\mwdm^{-1}$ for the source models shown in Fig.~\ref{fig:source-pop-tdist}, assuming $R=5\times10^5\,\mathrm{yr}^{-1}$ (\emph{left}) and $R=5\times10^4\,\mathrm{yr}^{-1}$ (\emph{right}).}
\label{fig:source-pop-constraint}
\end{figure}

The inferred WDM mass depends on the BBH redshift distribution because the strong-lensing probability increases with source redshift. Populations extending to higher redshift therefore produce more lensed events and can yield tighter constraints. Current LVK observations constrain the BBH population primarily at $z\lesssim1$ and do not determine its evolution out to the redshifts accessible to XG detectors. We therefore consider several plausible models: the population-synthesis predictions of Belczynski~\cite{Belczynski_2016a,Belczynski_2016nat} and Dominik~\cite{Dominik_2013}, a merger rate uniform in comoving volume, and models based on the Madau-Dickinson star-formation history~\cite{Madau_Dickinson_2014}. To relate the merger epoch to the star-formation history, we use three delay-time models: zero delay (mergers occur soon after star formation), flatlog (a log-uniform distribution spanning {$10^7 - 10^{10}$} yr), and an exponential distribution with a characteristic time of $0.1\,\mathrm{Gyr}$~\cite{Vitale_2019}. Figure~\ref{fig:source-pop-tdist} shows these source distributions and the corresponding lensing time-delay distributions.

Here we treat each assumed source distribution as known; uncertainties in its reconstruction are considered in Sec.~\ref{sec:source2}. We simulate lensed catalogues in CDM and recover them with WDM templates, considering BBH detection rates from $5\times10^4$ to $5\times10^5\,\mathrm{yr}^{-1}$. As shown in Fig.~\ref{fig:source-pop-constraint}, the Dominik and uniform models yield the tightest upper limits on $\mwdm^{-1}$ because their extended high-redshift support produces more lensed events. Table~\ref{tab:source-pop-constraint} summarises the upper limits and expected event counts. Across the source models considered here, the upper limits on $\mwdm^{-1}$ differ by less than a factor of two. The forecast therefore depends only moderately on the poorly known high-redshift BBH population.

\begin{table*}[tbh]
\centering
\begin{tabular}{c c c c c c c}
\hline
\hline
\makecell{{Detection rate} $R$ \\ ($\mathrm{yr}^{-1}$)} & \makecell{{Dominik}\\{$\Lambda_\ell = 37372$}} & \makecell{{Belczynski}\\{$\Lambda_\ell = 20553$}} & \makecell{{Uniform}\\{$\Lambda_\ell=36626$}} & \makecell{{Flatlog}\\{$\Lambda_\ell=20407$}} & \makecell{{Exp ($\tau = 0.1\;\mathrm{Gyr}$)}\\{$\Lambda_\ell=22054$}} &  \makecell{{zero delay} \\{$\Lambda_\ell$=}{23386}} \\
			\hline
			\hline
			$5\times10^5$ & 0.039   & 0.058      & 0.033   & 0.058   & 0.056                     & 0.053      \\
			$1\times10^5$ & 0.053   & 0.081      & 0.045   & 0.079   & 0.078                     & 0.075      \\
			$5\times10^4$ & 0.062   & 0.095      & 0.053   & 0.094   & 0.093                     & 0.087   \\ 
			\hline 
			\hline
\end{tabular}
\caption[Upper bounds (95\% limit) on $\mwdm^{-1}$ across various redshift distribution models, analysed for three merger rates ranging from optimistic to pessimistic scenarios.]{95\% upper limits on $\mwdm^{-1}$ (in $\mathrm{keV}^{-1}$) for different source redshift distributions, assuming three BBH detection rates ranging from optimistic to pessimistic scenarios. Dominik and Uniform source distributions yield stronger constraints due to their extended high-redshift support, resulting in more lensed events. The expected numbers of lensed events, $\Lambda_\ell$, are shown for a BBH detection rate of $R = 5\times 10^5\;\mathrm{yr}^{-1}$, $\tobs=10\;\mathrm{yr}$; values for other rates can be obtained through linear scaling.}
\label{tab:source-pop-constraint}
\end{table*}

\subsection{Effect of measurement errors in reconstructing the BBH redshift distribution from unlensed events}
\label{sec:source2}

\begin{figure}[tbh]
\includegraphics[height=1.63in]{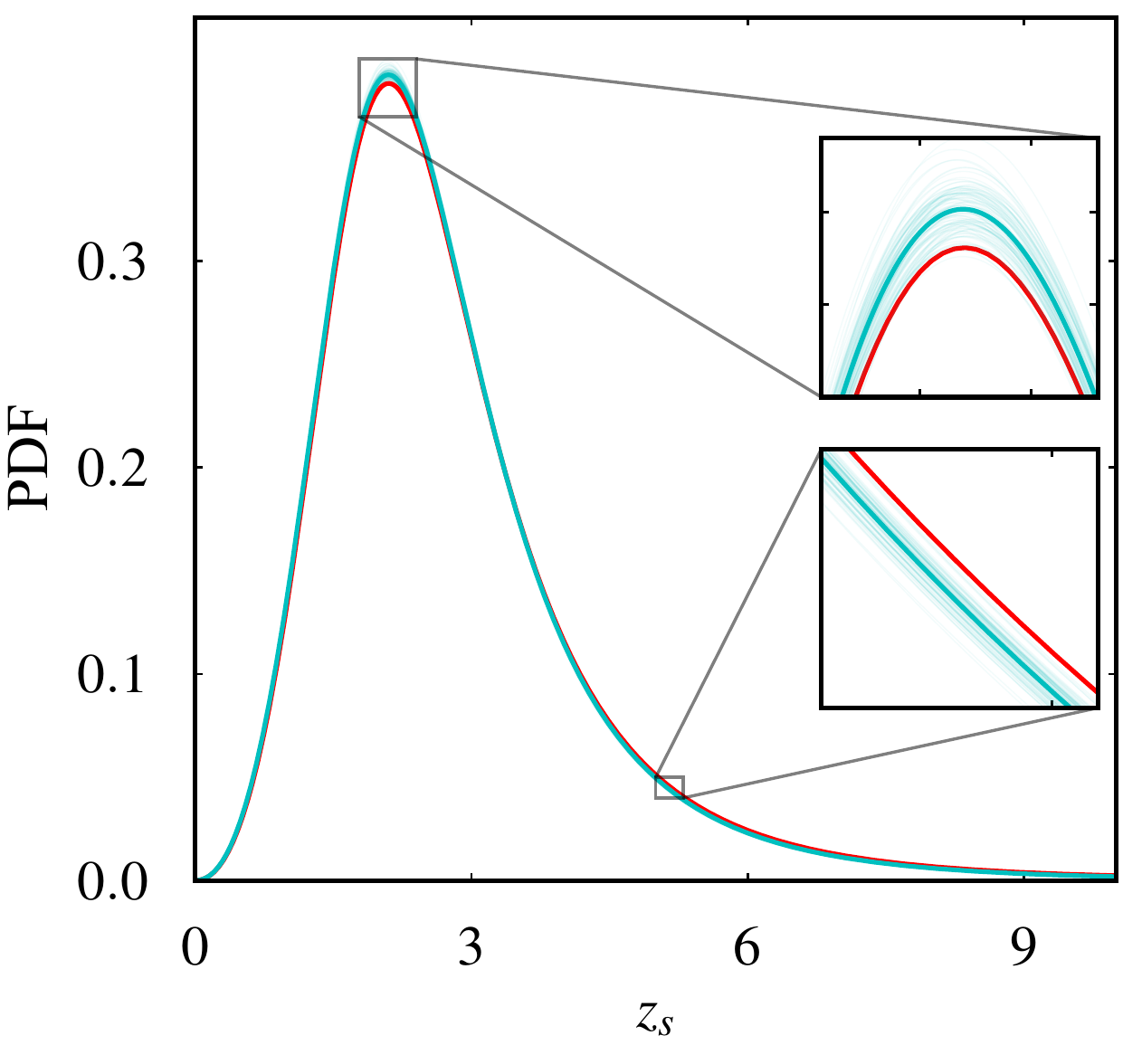}
\includegraphics[height=1.63in]{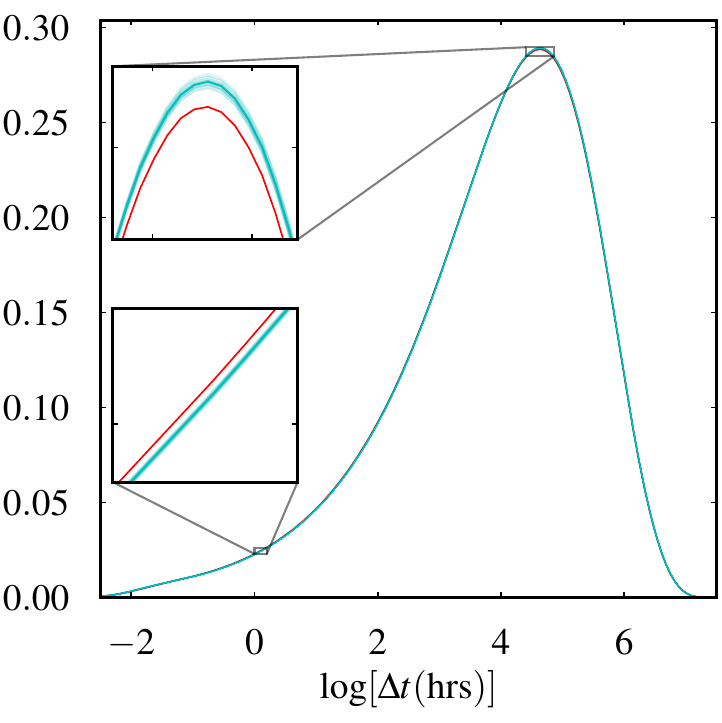}
\caption[Uncertainty in the reconstructed source redshift distribution]{\emph{Left:} Fiducial source redshift distribution (red), reconstructed distributions based on~\cite{Vitale_2019} (thin cyan), and their mean (thick cyan). \emph{Right:} Corresponding strong-lensing time-delay distributions.}  	
\label{fig:source2-dists}
\end{figure}

\begin{figure}[h]
\includegraphics[height=1.63in]{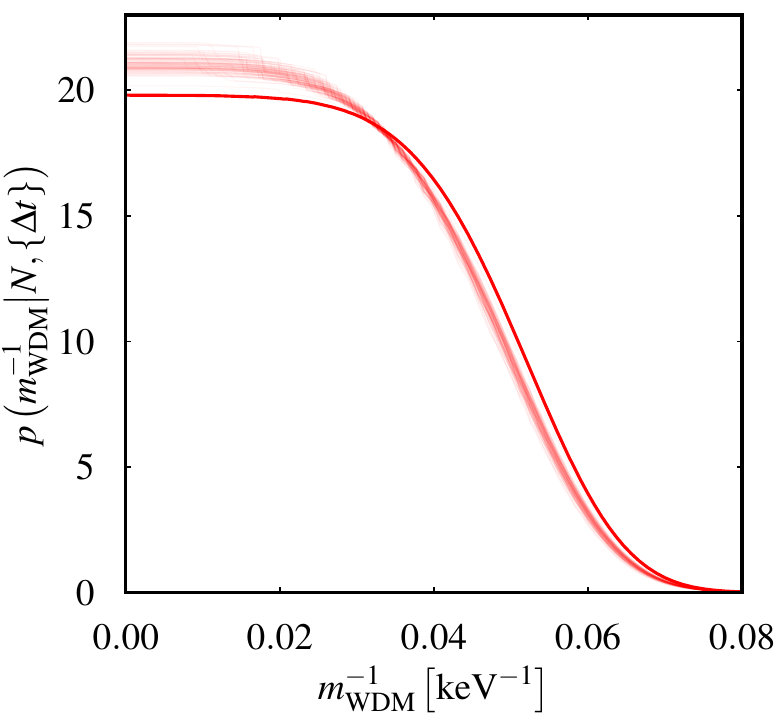}
\includegraphics[height=1.63in]{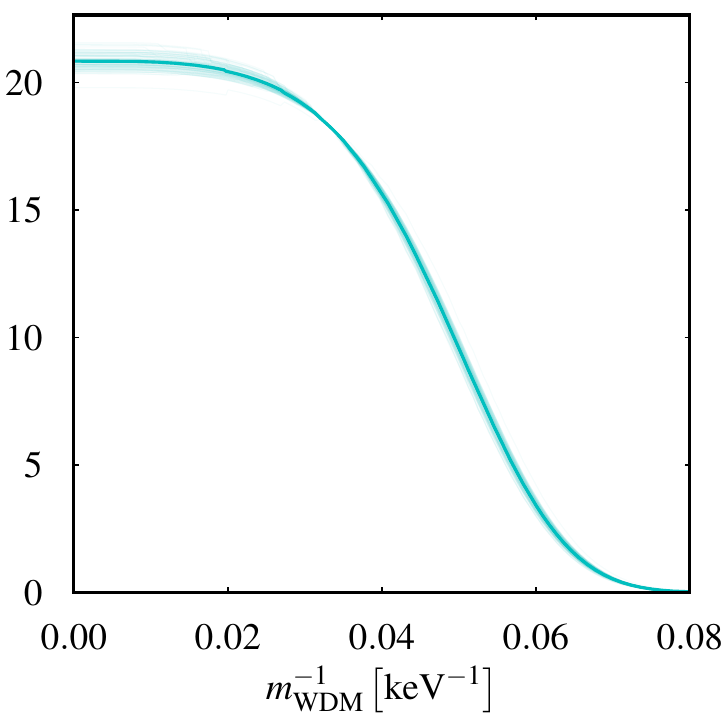}
\caption[Effect of source-redshift reconstruction errors on $m_{\mathrm{wdm}}^{-1}$]{\emph{Left:} Posteriors of $m_{\mathrm{wdm}}^{-1}$ obtained from a CDM catalogue generated with the fiducial redshift distribution, using either that distribution (thick red) or its reconstructions (thin curves). The shift arises from bias in the reconstructed source distributions. \emph{Right:} Posteriors for a catalogue generated with the mean reconstructed distribution (thick cyan) and analysed with the individual reconstructions (thin cyan), showing the effect of statistical reconstruction uncertainty after removing the mean bias.}
\label{fig:source2-post}
\end{figure}

We expect only a small fraction of BBH mergers to be strongly lensed. By the time we detect enough lensed events, we will also have detected many more unlensed mergers. We can use these unlensed events to reconstruct the redshift distribution of the BBH source population. In this section, we propagate uncertainties in the reconstruction of the BBH redshift distribution into the $\mwdm^{-1}$ constraint. Reference~\cite{Vitale_2019} forecast the recovery of a parametric merger-rate density, based on the Madau--Dickinson star-formation history and a delay-time distribution, from $\sim 5\times10^4$ BBH detections with XG detectors. We use their posterior samples to estimate the resulting uncertainty in our inference.

A complete treatment would jointly infer $\mwdm^{-1}$ and the parameters governing the source distribution. As a computationally inexpensive approximation, we adopt a fiducial distribution based on the Madau-Dickinson model and an exponential delay-time distribution with characteristic time $0.1\,\mathrm{Gyr}$. We draw merger-rate distributions from the posterior samples of~\cite{Vitale_2019}, convert them into normalised source redshift distributions, and repeat the $\mwdm^{-1}$ inference for each draw. Averaging the resulting posteriors approximates marginalisation over the source-population parameters. The left panel of Fig.~\ref{fig:source2-dists} compares the fiducial distribution used to simulate a CDM catalogue with the reconstructed distributions and their mean. The right panel shows the corresponding lensing time-delay distributions.

Figure~\ref{fig:source2-post} shows the reconstructed posterior distributions of $\mwdm^{-1}$. The left panel shows a small displacement between the posterior obtained with the fiducial source distribution (thick line) and those obtained with its reconstructions (thin lines). This shift originates from a small bias in the population reconstruction itself (see Fig.~4 of~\cite{Vitale_2019}), rather than from statistical uncertainty alone. When the mean reconstructed distribution is instead used to generate the catalogue, the individual reconstructions yield mutually consistent posteriors (see the right panel of Fig.~\ref{fig:source2-post}).

Thus, at the precision forecast in Ref.~\cite{Vitale_2019}, statistical uncertainty in the reconstructed source distribution has little effect on the $\mwdm^{-1}$ constraint. A biased inference of the population model, however, can result in a corresponding bias in the inferred WDM mass. An unbiased population reconstruction is therefore necessary. 

\subsection{Effect of HMF modelling errors}\label{sec:lens}

\begin{figure}[h]
\includegraphics[height=1.7in]{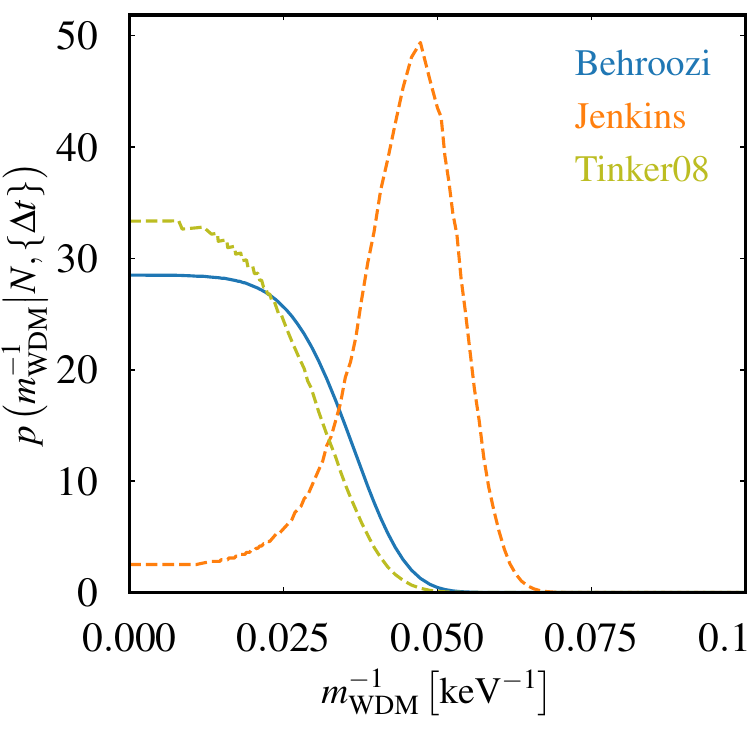}
\includegraphics[height=1.7in]{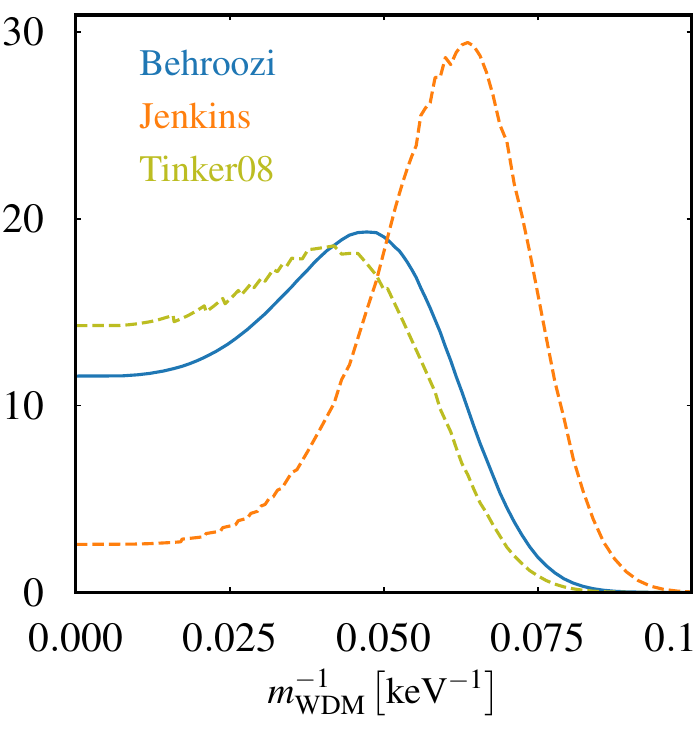}
\caption[Inference of $\mwdm^{-1}$ with different HMF prescriptions]{Posteriors of $\mwdm^{-1}$ for a mock catalogue generated with the Behroozi HMF and analysed with Behroozi (solid) or alternative HMF prescriptions (dashed). The \emph{left} and \emph{right} panels assume $R=5\times10^5\,\mathrm{yr}^{-1}$ and $R=10^5\,\mathrm{yr}^{-1}$, respectively. Using the Jenkins HMF biases the WDM inference because it differs from Behroozi at low redshifts and low masses, whereas Tinker08 is close to Behroozi (see Fig.~\ref{fig:hmf-sigma}).}
\label{fig:lens-post}
\end{figure}

\begin{figure}[h]
\includegraphics[width=\columnwidth]{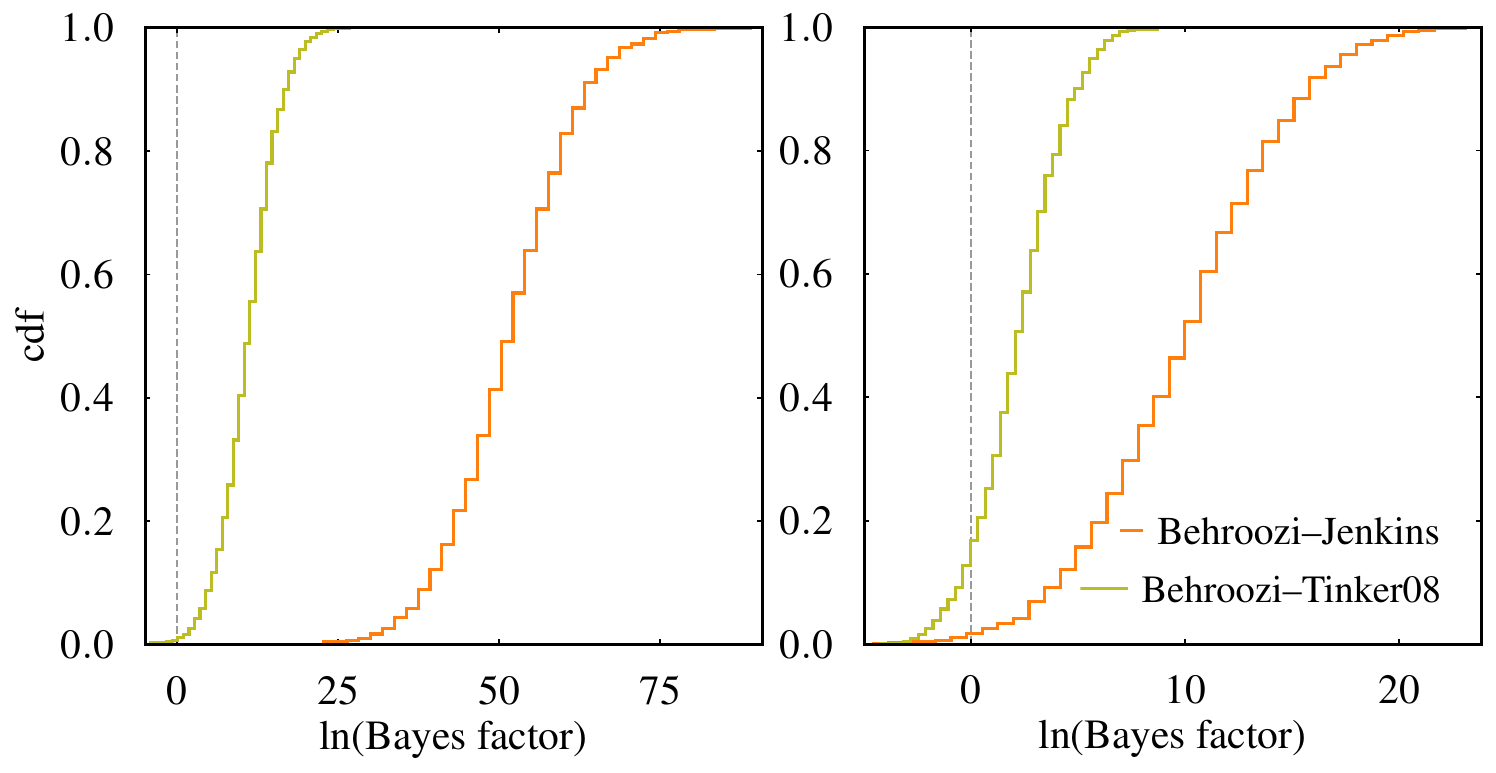}
\caption[Cumulative distribution of log Bayes factors comparing different HMF models.]{Cumulative distribution of log Bayes factors comparing different HMF models. Results are shown for detection rates of $R = 5\times10^5\;\mathrm{yr}^{-1}$ (left) and $R = 10^5\;\mathrm{yr}^{-1}$ (right). Data are simulated using the Behroozi model and analysed using Jenkins or Tinker08 (see legend). Positive log Bayes factors favour the true (Behroozi) model. }
\label{fig:lens-bayes-factor}
\end{figure}

The mass-redshift distribution of lenses determines both the optical depth and the time-delay distribution. For our fiducial model, we derive them from the HMF over $10^8$--$10^{15}\,M_\odot$ and out to the redshifts relevant to the source population. Different fitting functions, simulation calibrations, and halo-mass definitions lead to differences among HMF prescriptions. We therefore test how using a mismatched HMF biases the inferred WDM mass. This is particularly relevant for low-mass and high-redshift haloes, which are difficult to calibrate directly with electromagnetic observations.

We compare the Behroozi~\cite{Behroozi_2013}, Tinker08~\cite{Tinker_2008}, and Jenkins~\cite{Jenkins_2001} prescriptions of the HMF. We generate CDM catalogues using Behroozi as the fiducial HMF and analyse them with each prescription. Figure~\ref{fig:lens-post} shows the results for $R=5\times10^5$ and $10^5\,\mathrm{yr}^{-1}$. Inference of $\mwdm^{-1}$  with the ``true'' model is unbiased, whereas the larger mismatch introduced by Jenkins biases the inferred $\mwdm^{-1}$.

We quantify the distinguishability of the HMF prescriptions using pairwise Bayes factors computed for  $\sim 1200$ independent catalogues (Fig.~\ref{fig:lens-bayes-factor}). The data favour the Behroozi model (the ``correct'' model) over the alternatives, most strongly against Jenkins. At the lower event rate, the Bayes factors decrease because the catalogues are less informative, although Behroozi remains preferred. Bayesian model comparison can therefore diagnose substantial HMF mismatch among a specified set of candidate prescriptions. It does not, however, remove uncertainty shared by all candidates or establish that any one fitting function is an exact description of the true HMF.

\subsection{Effect of the assumed relation between halo mass and velocity dispersion}
\label{sec:mass-sigma}

\begin{figure}[tbh]
\includegraphics[width=0.98\columnwidth]{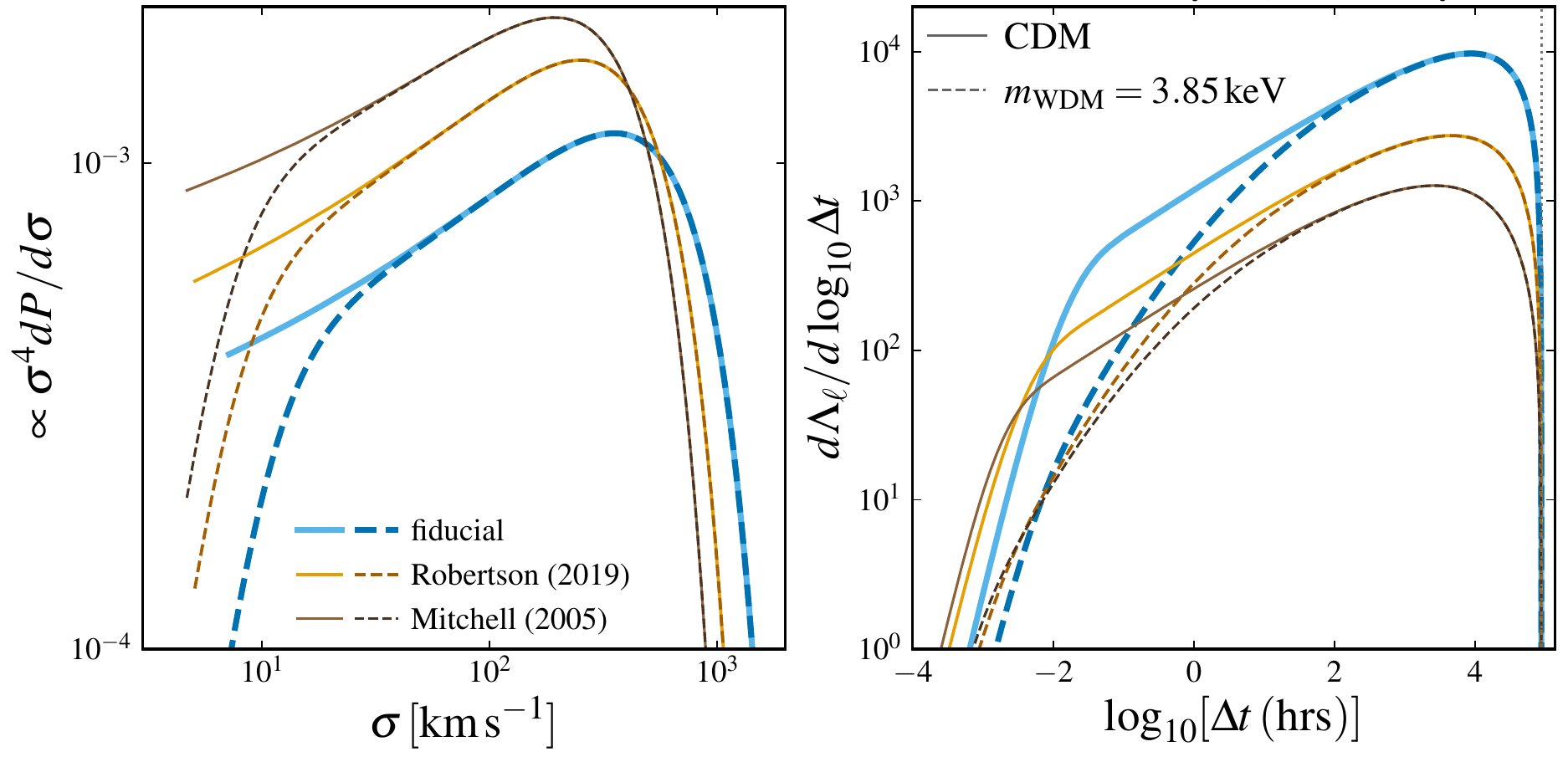}
\caption{\emph{Left:} The $\sigma^4$-weighted velocity-dispersion distribution of lenses at $z_\ell = 0.2$. Solid lines show CDM predictions for different prescriptions for the $M$--$\sigma$ mapping (colours; see legend), while dashed lines show the corresponding WDM predictions for $\mwdm = 3.85\,\mathrm{keV}$. For each prescription, both distributions are normalised by the corresponding CDM optical depth. \emph{Right:} The expected time-delay distribution of lensed events, $d\Lambda_\ell/d\log_{10}\Delta t$, assuming a merger rate of $R = 5 \times10^5 ~\mathrm{yr}^{-1}$ and an observing period of $T_{\rm obs} = 10\,\mathrm{yr}$ (dotted vertical line). The alternative prescriptions shift the lens population and the WDM cutoff to lower $\sigma$ and shorter $\Delta t$, where fewer events contribute.}
\label{fig:sigma-dist}
\end{figure}

The HMF is given in terms of the halo mass $M$, while our fiducial SIS lens model is set by the velocity dispersion $\sigma$. The mapping between them [Eq.~\eqref{eq:HMtosigma}] is therefore a key input. Realistically, this mapping is not unique and depends on the definition of halo mass, the epoch at which the halo is assumed to be virialised, and how the halo is related to the inner region that sets the Einstein radius.  In galaxy-scale haloes, baryons dominate the inner region and make the total profile close to isothermal, making the SIS assumption reasonable. However, low-mass haloes host few baryons, and the SIS description may not be accurate. To capture the full range of halo masses, we need a composite lens model of baryons and dark matter, which we defer to a forthcoming study.

Within the SIS model, we now test how the $M$--$\sigma$ mapping affects our results. Our fiducial relation uses the virial overdensity relative to the mean density at $z_\ell$. It sets $\sigma$ to the circular velocity at the halo radius. At fixed $M$, this $\sigma$ appears to be larger than the stellar velocity dispersions of early-type galaxies~\cite{Dutton_2010}. The fiducial relation is therefore optimistic. We compare it with two prescriptions from the literature. Robertson et al.~\cite{2020MNRAS.495.3727R} use $M_{200}$, defined relative to the critical density at $z_\ell$. They treat each halo as an SIS out to $r_{200}$, which gives $\sigma^2=GM_{200}/(2r_{200})$. Mitchell et al.~\cite{Mitchell_2005}, also treating each halo as an SIS, take its circular velocity from Ref.~\cite{Newman_2000}, with the virial overdensity of Ref.~\cite{Bryan_1998}. They evaluate this velocity at the formation redshift of the halo, not at $z_\ell$. Following Ref.~\cite{Lacey_1994}, the formation redshift is taken to be the epoch when the halo first had at least half its final mass.

\begin{figure}[tbh]
\includegraphics[width=0.8\columnwidth]{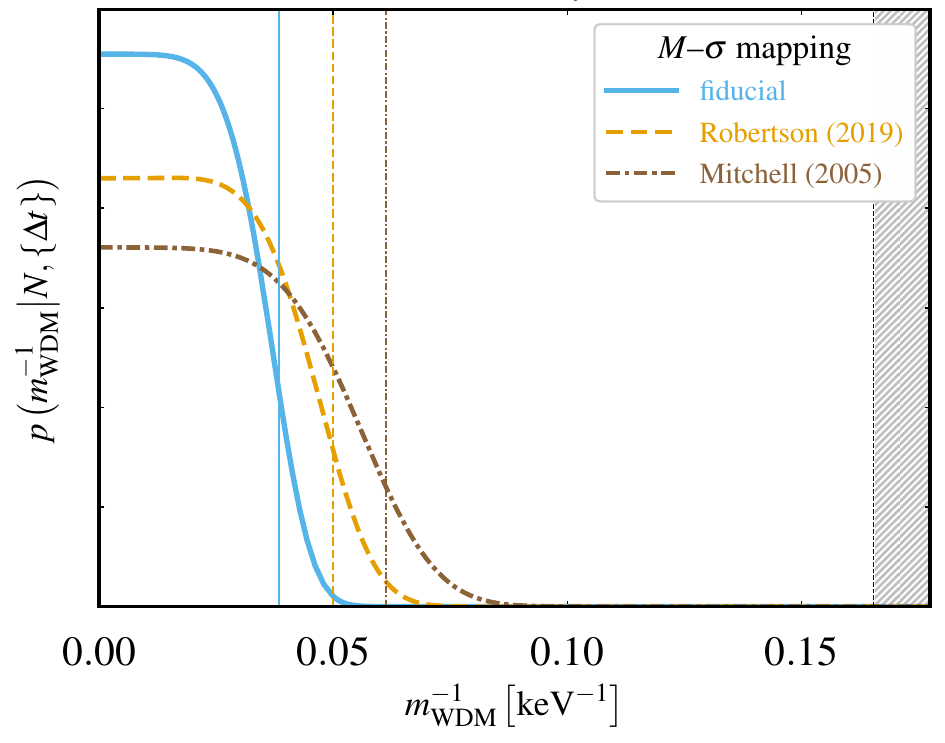}
\caption{Posterior distributions of $\mwdm^{-1}$ for the three $M$--$\sigma$ relations considered in this work (see legend), assuming $R = 5\times10^{5}\,\mathrm{yr^{-1}}$. Vertical lines of the corresponding colours mark the $95\%$ upper limits. Both alternative relations predict a smaller $\sigma$ at fixed halo mass, weakening the lower bound on $\mwdm$ from $26\,\mathrm{keV}$ (fiducial) to $20\,\mathrm{keV}$ (Robertson) and $16\,\mathrm{keV}$ (Mitchell). The hatched region is excluded by the current bound, $\mwdm \gtrsim 6\,\mathrm{keV}$.}
\label{fig:mass-sigma}
\end{figure}

At fixed halo mass and redshift, both alternative prescriptions predict a smaller velocity dispersion than our fiducial model. Since the strong-lensing cross-section scales as $\sigma^4$, each halo becomes a less efficient lens. The $\sigma^4$-weighted lens population also shifts towards lower $\sigma$ (left panel of Fig.~\ref{fig:sigma-dist}). WDM suppresses the HMF below a characteristic halo mass, which the alternative prescriptions map to smaller velocity dispersions; the WDM and CDM distributions therefore separate at lower $\sigma$. Since $\Delta t$ also scales as $\sigma^4$, the reduced contribution from low-mass lenses suppresses the abundance of events with short time delays even in CDM, making the WDM signature harder to distinguish. The difference between WDM and CDM is thus concentrated in a region that contributes relatively few lensed events. For example, at $\mwdm = 3.85\,\mathrm{keV}$, WDM reduces the expected number of lensed events relative to CDM by $8.3\%$ in the fiducial model, but only $6.7\%$ and $6.0\%$ under the two alternative prescriptions. Together, the smaller sample of lensed events and the smaller fractional WDM imprint weaken the constraints on $\mwdm$ (see Fig.~\ref{fig:mass-sigma}).

In reality, the $M$--$\sigma$ relation is not a single function. It depends on halo concentration, baryon content, formation history and, for WDM haloes, on $\mwdm$ itself, with scatter at fixed $M$. A robust analysis should calibrate this relation and its scatter with hydrodynamical simulations or semi-analytic models, and marginalise over it. We will address this, together with composite lens models, in our forthcoming study.

\subsection{Effect of the assumed range of halo masses}
\label{sec:mass-range}

\begin{figure}[tbh]
\includegraphics[width=0.8\columnwidth]{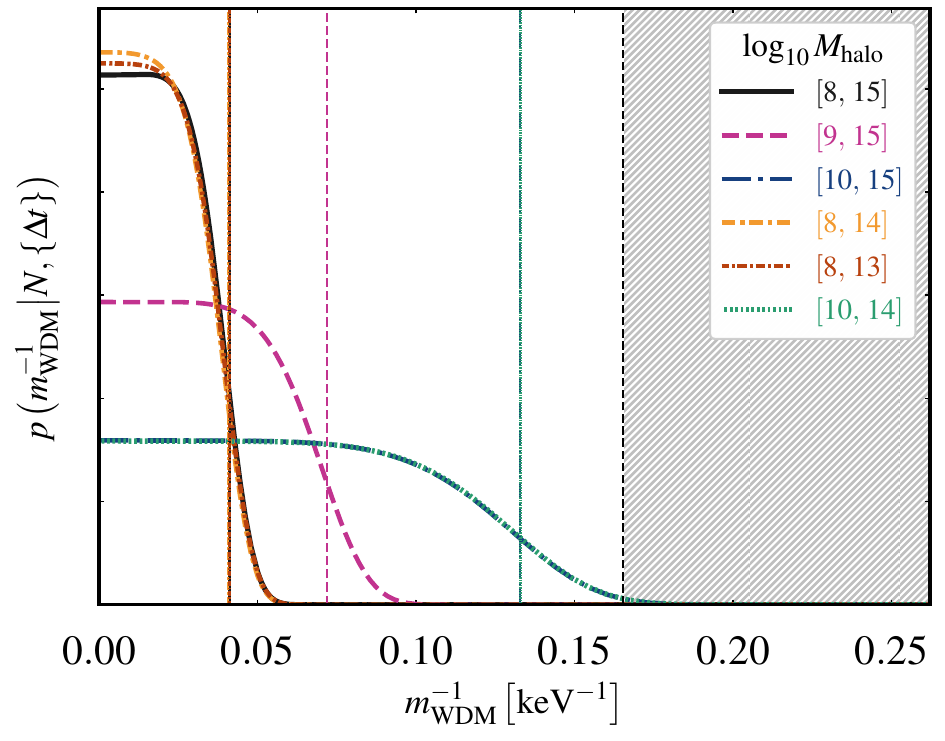}
\caption{The posterior on $\mwdm^{-1}$ for different halo-mass ranges, assuming a merger
	rate of $R = 5\times10^{5}\,\mathrm{yr^{-1}}$. Each mass range has its own colour and line
	style, and the vertical line in the same colour and style marks its $95\%$ upper limit on
	$\mwdm^{-1}$. Lowering the upper halo-mass limit from $10^{15}$ to $10^{13}\,M_\odot$ leaves
	the constraint almost unchanged. Raising the lower limit weakens it substantially. Most of the constraining power therefore comes from the lightest haloes, $10^{8}$--$10^{10}\,M_\odot$. The hatched region is excluded by the current bound, $\mwdm \gtrsim 6\,\mathrm{keV}$.}
\label{fig:mass-range}
\end{figure}

Our fiducial lens population spans a halo mass range $10^8$--$10^{15}\,M_\odot$. As discussed in the previous section, we do not expect low-mass ($\lesssim 10^9 M_\odot$) and high-mass ($\gtrsim 10^{13} M_\odot$) lenses to be well described by the SIS model. Low-mass haloes contain few stars, and their inner density profiles are expected to be shallower than isothermal~\cite{2020MNRAS.495.3727R}. High-mass haloes are likely to host galaxy clusters, which can have non-trivial shapes. In the low-mass regime, the lens is likely to be better described by the density profile of the dark matter (e.g., the Navarro--Frenk--White profile for CDM). At the high-mass end, we will need composite lens models that are calibrated to simulations and observations to accurately describe the effect of the dark matter, gas and stars. This is part of our upcoming work. 

To obtain a conservative estimate of the effect of lens mismodelling at the low- and high-mass ends on our forecasts, we restrict the halo mass range considered.  We vary the lower and upper mass limits, $M_{\rm min}$ and $M_{\rm max}$, and repeat the inference (Fig.~\ref{fig:mass-range}). As expected, changing the upper limit has little effect, since massive haloes lie far above $M_{\rm hm}$: lowering $M_{\rm max}$ from $10^{15}\,M_\odot$  to $10^{13}\,M_\odot$ does not affect the upper limit on $\mwdm^{-1}$. The lower limit, in contrast, controls the constraint. Raising $M_{\rm min}$ from $10^8$ to $10^9$ and $10^{10}\,M_\odot$ increases the upper limit from $0.041$ to $0.072$ and $0.132$, i.e.\ $\mwdm\gtrsim24.3$, $13.8$, and $7.6\,\mathrm{keV}$, respectively. Roughly, the upper limit on $\mwdm^{-1}$ scales as $M_{\rm min}^{1/4}$. Note that this is a conservative estimate: including appropriately modelled low-mass haloes in the analysis will improve the constraints, at least moderately. 

\subsection{Effect of contamination}
\label{sec:contamination-DM}

\begin{figure}[h]
\includegraphics[height=1.73in]{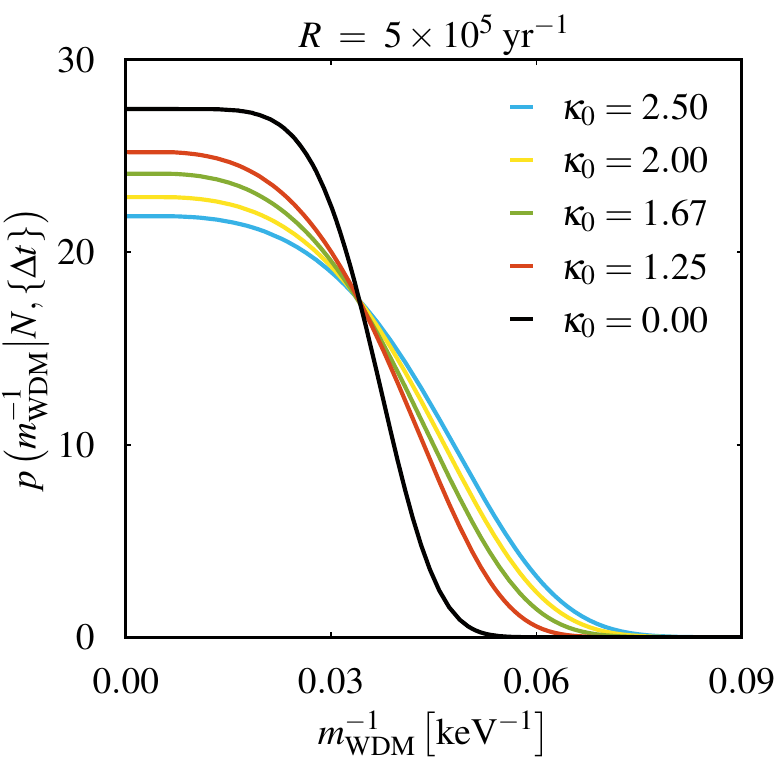}
\includegraphics[height=1.73in]{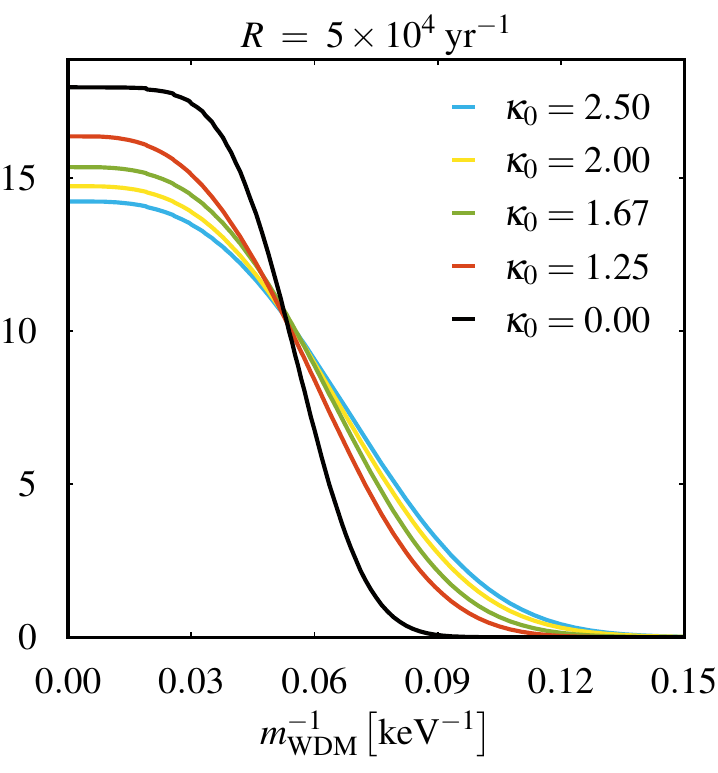}
\caption[Posterior distributions of $\mwdm^{-1}$ in the presence of contamination]{Posterior distributions of $\mwdm^{-1}$ for different values of $\kappa_0=\alpha/\epsilon$, quoted in units of $10^{-9}$. The \emph{left} and \emph{right} panels assume $R=5\times10^5\,\mathrm{yr}^{-1}$ and $5\times10^4\,\mathrm{yr}^{-1}$, respectively, with $\tobs=10\,\mathrm{yr}$. The case $\kappa_0=0$ contains no contamination. Increasing contamination broadens the posteriors.}
\label{fig:contamination1}
\end{figure}

\begin{figure}[tbh]
\includegraphics[height=1.72in]{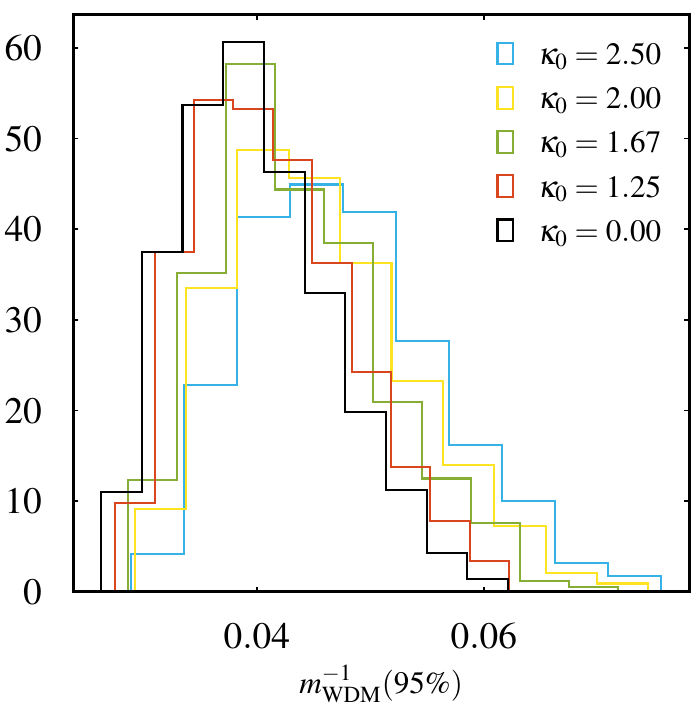}
\includegraphics[height=1.72in]{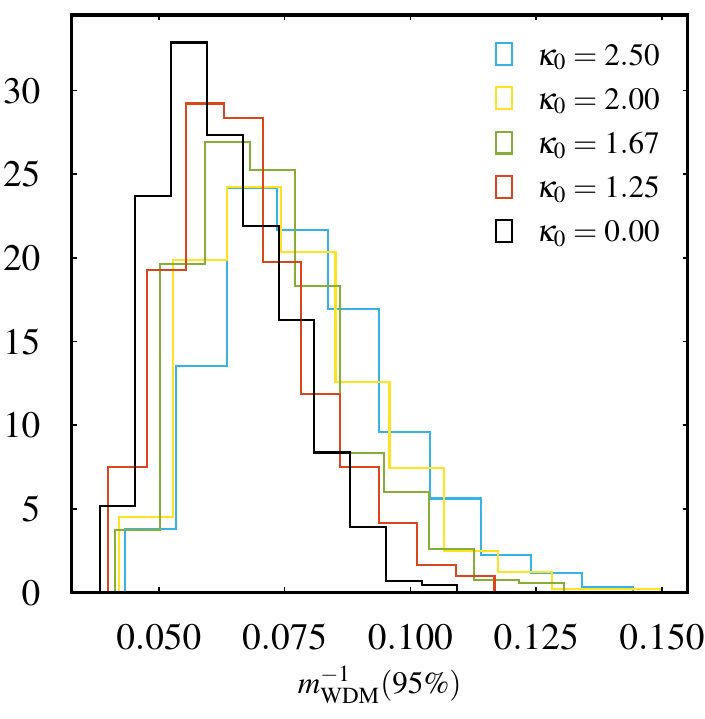}
\caption[Distribution of upper limits on $\mwdm^{-1}$ in the presence of contamination]{Distribution of the $95\%$ upper limit on $\mwdm^{-1}$ across 1200 independent catalogues, assuming $R=5\times10^5\,\mathrm{yr}^{-1}$ (\emph{left}) and $5\times10^4\,\mathrm{yr}^{-1}$ (\emph{right}), with $\tobs=10\,\mathrm{yr}$. Increasing contamination shifts the limits towards slightly larger values.}
\label{fig:contamination2}
\end{figure}

Searches for strongly lensed GW pairs are neither perfectly efficient nor free of false identification~\cite{haris2018,Srasthi_ML_2021,Liu_2021,More_2022,GOLUM2_2023,Jose_phazap_2023,Lo_2023,SLICK_2024,Barsode_2024_PO2,GLANCE_2024,Barsode:2025agk}. Such searches have already been applied to the observed BBH events in the LVK data~\cite{Hannuksela:2019kle,Dai:2020tpj,Liu:2020par,LIGOScientific:2021izm, LIGOScientific:2023bwz,abac2025gwtclens,Ezquiaga:2023xfe,Barsode:2026yqc}. These searches assess the significance of candidate lensed pairs against a background of unrelated event pairs, which is closely related to the false-alarm probability considered here. We characterise a search by its false-alarm probability per candidate pair, $\alpha$, and its efficiency for true lensed pairs, $\epsilon$~\cite{Caliskan_lensing_luck_2023}. The resulting catalogue contains detected lensed systems and unrelated pairs misclassified as lensed. These false associations could bias our inference of the dark-matter mass. We show that contamination can be modelled and its effects alleviated, provided the detection efficiency and false-identification probability of the lensing search pipeline are well characterised. These quantities can be estimated through extensive simulations with the lensing search pipeline~(see, e.g.~\cite{Barsode:2025agk}). 

Following Ref.~\cite{Jana_2024_cosmo}, let $\Lambda$ and $\Lambda_\ell$ be the expected numbers of detectable BBH events and lensed events, respectively, and define the lensing fraction $u\equiv\Lambda_\ell/\Lambda$. For $\Lambda\gg1$, the expected ratio of false associations to detected lensed events is
\begin{equation}
\kappa \simeq \frac{\alpha \Lambda^2}{2} ~ \frac{1} {\epsilon u \, \Lambda} = \frac{\alpha}{\epsilon} \frac{\Lambda}{2 u} = \kappa_0 \frac{\Lambda}{2 u}, 
\end{equation}
where we have used $\alpha\Lambda^2/2$ for the expected number of false pairs and $\epsilon\Lambda_\ell = \epsilon u \Lambda$ for the expected number of recovered lensed events. We use $\kappa_0\equiv\alpha/\epsilon$ to characterise the operating point of the search~\cite{haris2018,Barsode_2024_PO2,Srasthi_ML_2021}. For example, achieving $\kappa\simeq0.1$ (corresponding to a catalogue purity of 0.9~\cite{Barsode:2025agk}) with $\Lambda\simeq10^6$ and $u=0.01$ requires operating at $\kappa_0 \simeq 10^{-9}$. The dependence of $\kappa$ on $\mwdm^{-1}$ and $T_{\rm obs}$ through $u$ and $\Lambda$ is left implicit. 

The expected size of the candidate catalogue, including the effect of contamination, is then
\begin{equation}
\label{eq:mix_lambda}
\Lambda^{\mathrm{c}}_\ell(\mwdm^{-1}) = \epsilon \left(1+\kappa\right)\Lambda_\ell(\mwdm^{-1}). 
\end{equation} 
The corresponding normalised time-delay distribution is the mixture
\begin{equation}
\label{eq:mix_timedel_dist}
\frac{dP^{\mathrm{c}}}{d\Delta t}(\mwdm^{-1}) = \frac{\kappa}{1+\kappa}\frac{dP^{\mathrm{ul}}}{d\Delta t} + \frac{1}{1+\kappa}\frac{dP^\mathrm{det}}{d\Delta t}(\mwdm^{-1}), 
\end{equation}
where $dP^\mathrm{det}/d\Delta t$ is the detected time-delay distribution of lensed events, derived in Sec.~\ref{sec:lambda-p-deltat-calc}. For unrelated events independently and uniformly distributed within a continuous observing window, the time-delay distribution is 
\begin{equation}
\frac{dP^{\mathrm{ul}}}{d\Delta t} = \frac{2(\tobs- \Delta t)}{\tobs^2}~ \Theta(\tobs- \Delta t). 
\end{equation}

We generate CDM catalogues using the Dominik source distribution~\cite{Dominik_2013} and the Behroozi HMF~\cite{Behroozi_2013}. We fix $\alpha=10^{-9}$ per pair and vary $\epsilon=0.4,0.5,0.6,$ and $0.8$, corresponding to $\kappa_0=(2.5,2,1.67,1.25)\times10^{-9}$. For the adopted populations, these choices give contamination fractions of approximately $84\%$, $67\%$, $56\%$, and $42\%$, respectively. We model contamination using the mixture model in Eqs.~\eqref{eq:mix_lambda} and \eqref{eq:mix_timedel_dist}. Figure~\ref{fig:contamination1} and Table~\ref{tab:contamion} show the resulting constraints on $\mwdm^{-1}$.

Figure~\ref{fig:contamination1} shows posteriors from a single catalogue realisation for each value of $\kappa_0$. To quantify catalogue-to-catalogue fluctuations, we repeat the analysis for $\sim 1200$ independent realisations of the event count and time delays; the resulting distributions of upper limits are shown in Fig.~\ref{fig:contamination2}. Increasing $\kappa_0$ shifts the $95\%$ upper limits on $\mwdm^{-1}$ to larger values and therefore weakens the constraints. For the cases studied here, this degradation is comparable to the catalogue-to-catalogue statistical scatter.

We have described the lensing search by constant values of $\alpha$ and $\epsilon$, which should be understood as effective values averaged over the event population and the time delays. In practice, both depend on the event parameters, through the signal-to-noise ratios of the images, and on the time delay, since identification methods usually include a prior on the time delay~\cite{haris2018,Barsode_2024_PO2,Hannuksela:2025posterior}. At the shortest delays, the images can also overlap in the data, which reduces the search efficiency (e.g.~\cite{Chan:2026asym,Wadekar:2026unlensed}). A dependence on $\Delta t$ would change the shapes of the two distributions in Eq.~\eqref{eq:mix_timedel_dist}, and an error in the overall values would change $\kappa$ in Eq.~\eqref{eq:mix_lambda}. If neglected, these effects could bias the inferred $\mwdm^{-1}$, especially at short delays, where the WDM signature lies. They can be included by replacing the constant $\alpha$ and $\epsilon$ with functions of the event parameters and the time delay. Estimating these functions requires large simulations of lensed and unlensed event pairs with an identification method (e.g.~\cite{Barsode:2025agk,Janquart:2021qov,GOLUM2_2023,Lo:2021nae}), which are computationally expensive. We leave this to future work.

\begin{table}[h!]
\centering
\begin{tabular}{cccccc} 
			\hline
			\hline 
			$R\;[\mathrm{yr^{-1}}]$ & $\kappa_0 = 0$ & $\kappa_0 = 1.25$ & $\kappa_0 = 1.67$ & $\kappa_0 = 2$& $\kappa_0 = 2.5$\\ 
			\hline
			\hline 
			$5\times10^5$ & 0.039 & 0.040 & 0.042 &0.044&0.047\\ 
			$1\times10^5$& 0.053 & 0.055 & 0.06 &0.062 &0.066\\ 
			$5\times10^4$& 0.062 & 0.065 & 0.070 & 0.073 & 0.077 \\  
			\hline
			\hline
\end{tabular}
\caption{95\% credible upper limits on $\mwdm^{-1}$ (in $\mathrm{keV}^{-1}$) for different merger rates and values of $\kappa_0 = \alpha/\epsilon$, where $\alpha$ is the false-alarm probability and $\epsilon$ is the efficiency of the lensing identification method. Note that $\kappa_0$ is in units of $10^{-9}$. These limits are derived from posterior distributions, examples of which are shown in Fig.~\ref{fig:contamination1}.}
\label{tab:contamion}
\end{table}	

\subsection{Effect of a central core}\label{sec:core}

Our fiducial SIS model neglects possible cores in the total lens density profile. A finite primordial phase-space density can generate small cores in WDM haloes through the Tremaine--Gunn bound~\cite{TreamineGunn_1979}, although their size depends on the particle-production model and halo-formation history. For thermal WDM, analytic estimates and simulations typically find cores of order $10$--$50\,\mathrm{pc}$ for $\mwdm\sim1$--$2\,\mathrm{keV}$ in representative galaxy-scale haloes~\cite{Bode_2001,Hogan_2000,Villaescusa_2011,Macio_2012}. We examine how such a core changes the lensing rate and time-delay distribution.

Following Ref.~\cite{Bode_2001}, we adopt the phenomenological scaling for the core radius 
 \begin{equation}\label{eqn:core}
 r_{\mathrm{c}} \simeq 10\;\mathrm{pc} \left(\frac{\mathrm{keV}}{\mwdm}\right)^{2}\left(\frac{0.3}{\Omega_{m0}}\right)^{\frac{1}{2}} \left(\frac{100\;\mathrm{km}\;\mathrm{s}^{-1}}{\sigma}\right)^{\frac{1}{2}},	
 \end{equation} 
 where $\Omega_{m0}$ is the local matter density parameter. For a fixed halo mass, the halo velocity dispersion $\sigma$, and hence $r_c$, depend on redshift. Equation~\eqref{eqn:core} has approximately the redshift scaling found in Ref.~\cite{Villaescusa_2011}, but its normalisation is uncertain and can be larger than the value adopted here~\cite{Hogan_2000,Macio_2012}. Because a larger core would generally produce a larger change in the lensing observables, our chosen normalisation provides a relatively conservative illustration within this model.

\begin{figure}[h]
  \includegraphics[width=\columnwidth]{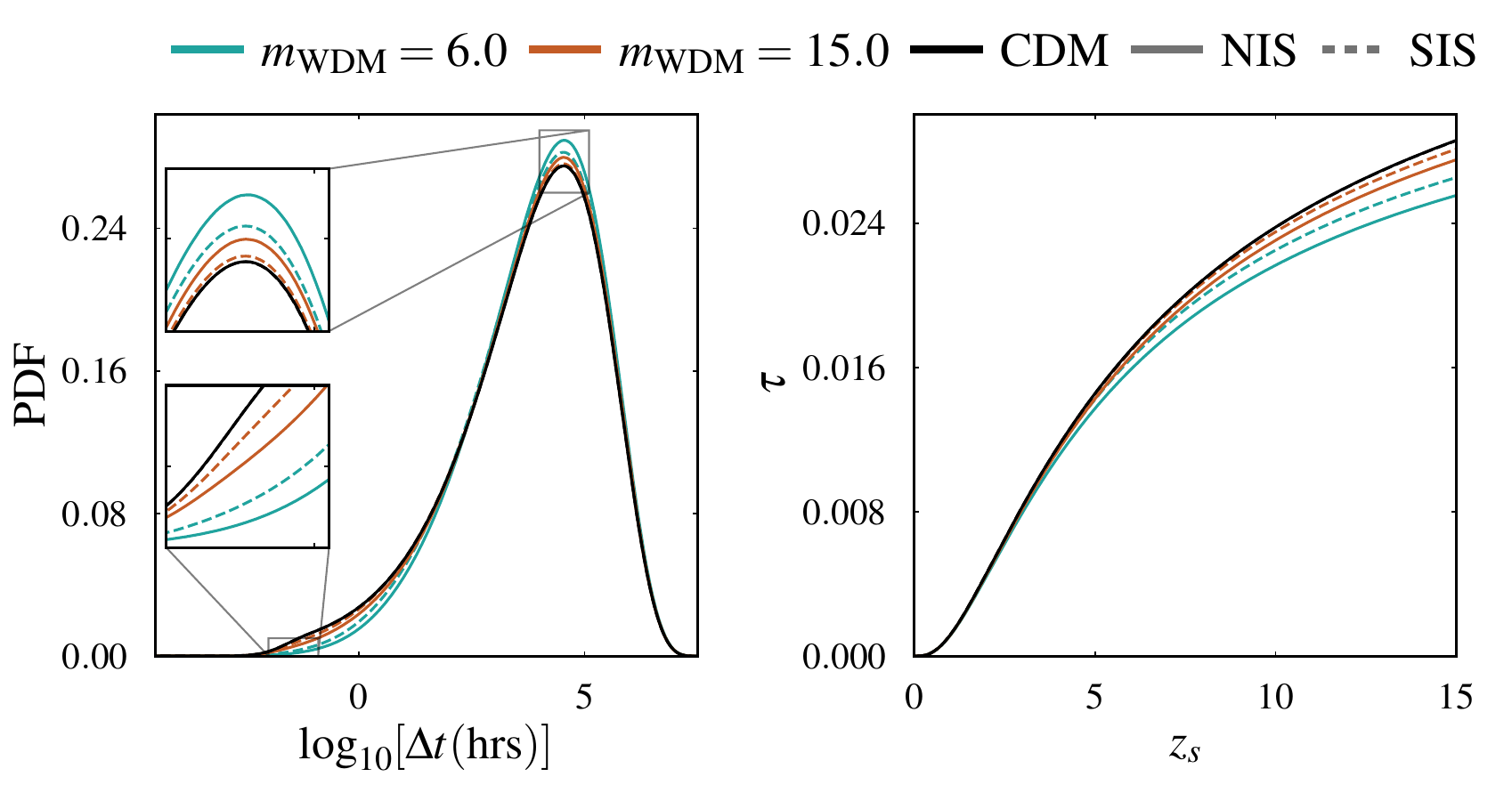}
\caption[Effect of a central core on the time-delay distribution and optical depth]{\emph{Left:} Time-delay distributions obtained with the core prescription in Eq.~\eqref{eqn:core}. The preferential removal of low-mass lenses shifts the normalised distribution towards longer delays. \emph{Right:} Corresponding strong-lensing optical depths. Relative to the SIS model, the core increases the separation between the WDM and CDM predictions.}
 \label{fig:core1}
 \end{figure}

 We model cored lenses using the NIS profile discussed in Sec.~\ref{sec:Lens-model}. A core has two competing effects. At fixed lens and source parameters, it reduces the delay between the bright images. It also shrinks the multiple-imaging cross-section and can eliminate multiple imaging altogether when the dimensionless core size $x_c=r_c/\xi_0$ exceeds $1/2$. The latter effect preferentially removes low-mass lenses, thereby suppressing the short-delay population. For the scaling in Eq.~\eqref{eqn:core}, massive haloes (large $\sigma$) have small $x_c$ and their lensing properties are nearly unchanged. In our calculation, the reduction of the low-mass lensing cross-section dominates: the normalised distribution shifts towards longer delays, while the total optical depth decreases (Fig.~\ref{fig:core1}). Both effects increase the difference between the adopted WDM and CDM predictions relative to the calculation using the SIS lens model. 

\begin{figure}[h]
 \includegraphics[width=0.98\columnwidth]{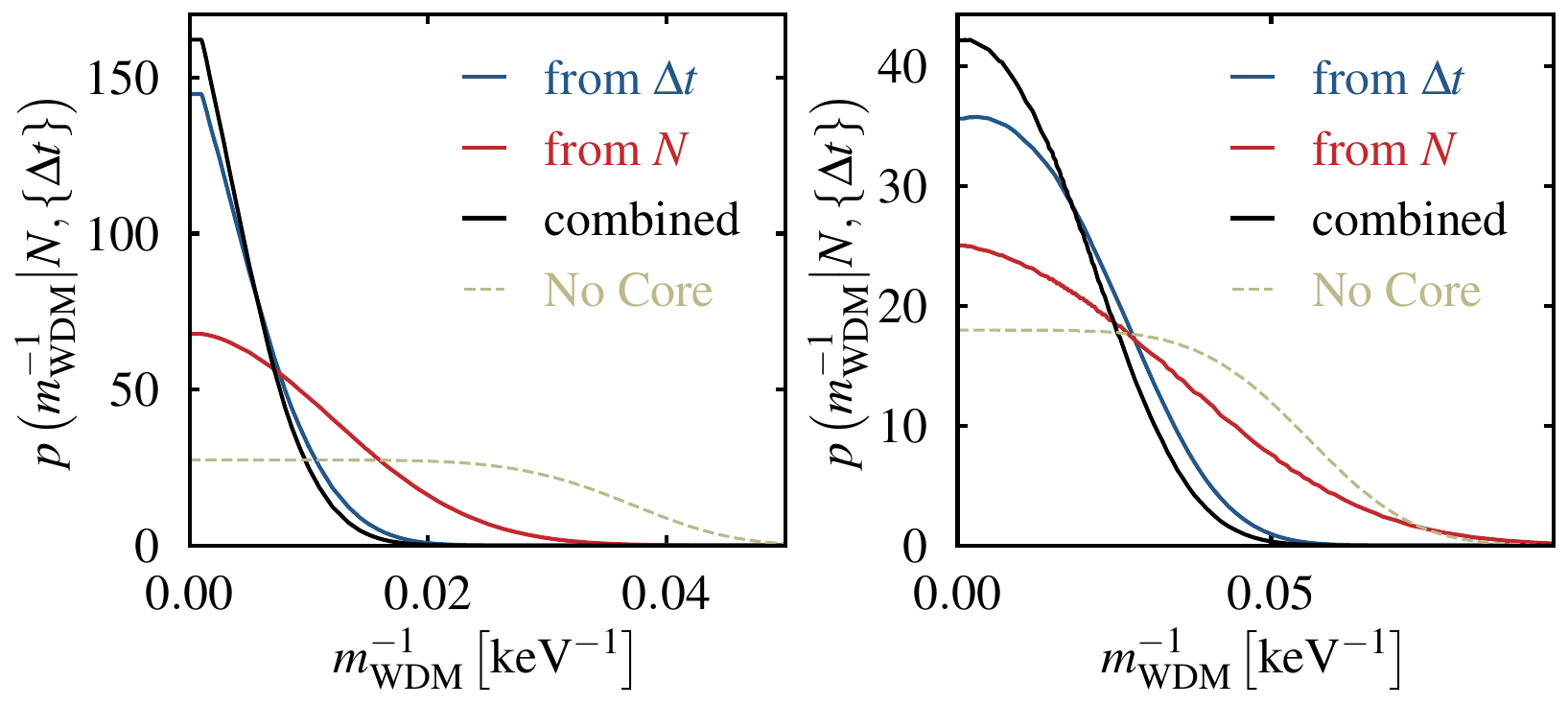}
\caption[Inference of $\mwdm^{-1}$ with cored and SIS lens models]{Posterior distributions of $\mwdm^{-1}$ from CDM catalogues analysed with cored templates using Eq.~\eqref{eqn:core}. The \emph{left} and \emph{right} panels assume $R=5\times10^5\,\mathrm{yr}^{-1}$ and $5\times10^4\,\mathrm{yr}^{-1}$, respectively, with $T_{\rm obs}=10\,\mathrm{yr}$. Dashed curves show the corresponding inference with SIS templates. }
 \label{fig:core2}
 \end{figure}

We generate CDM catalogues assuming our fiducial SIS lens model and infer $\mwdm^{-1}$ using templates constructed with the NIS profile (Fig.~\ref{fig:core2}). For $T_{\rm obs}=10\,\mathrm{yr}$, the resulting upper limits are $\mwdm^{-1}\leq0.011$ and $0.033$ for $R=5\times10^5$ and $5\times10^4\,\mathrm{yr}^{-1}$, respectively. The corresponding SIS limits are $0.039$ and $0.062$. Thus, within the specific core prescription of Eq.~\eqref{eqn:core}, including the WDM-dependent core strengthens the expected constraint.

This result should be interpreted with caution. Equation~\eqref{eqn:core} attributes the core entirely to the primordial velocity dispersion of WDM. Simulations indicate that such cores are small, typically of order $10^{-3}$ of the virial radius at formation, and are much smaller than the kiloparsec-scale cores inferred in some nearby low-surface-brightness galaxies~\cite{Villaescusa_2011,Macio_2012}. Baryonic cooling and feedback can also alter the total density profile relevant for strong lensing. A realistic treatment must therefore model the joint effects of dark matter and baryons and calibrate their redshift dependence with suitable simulations; we leave this to future work.

\subsection{Correlation with cosmological parameters}
\label{sec:cosmo-correlation}

\begin{figure}[h]
\includegraphics[width=0.49\columnwidth]{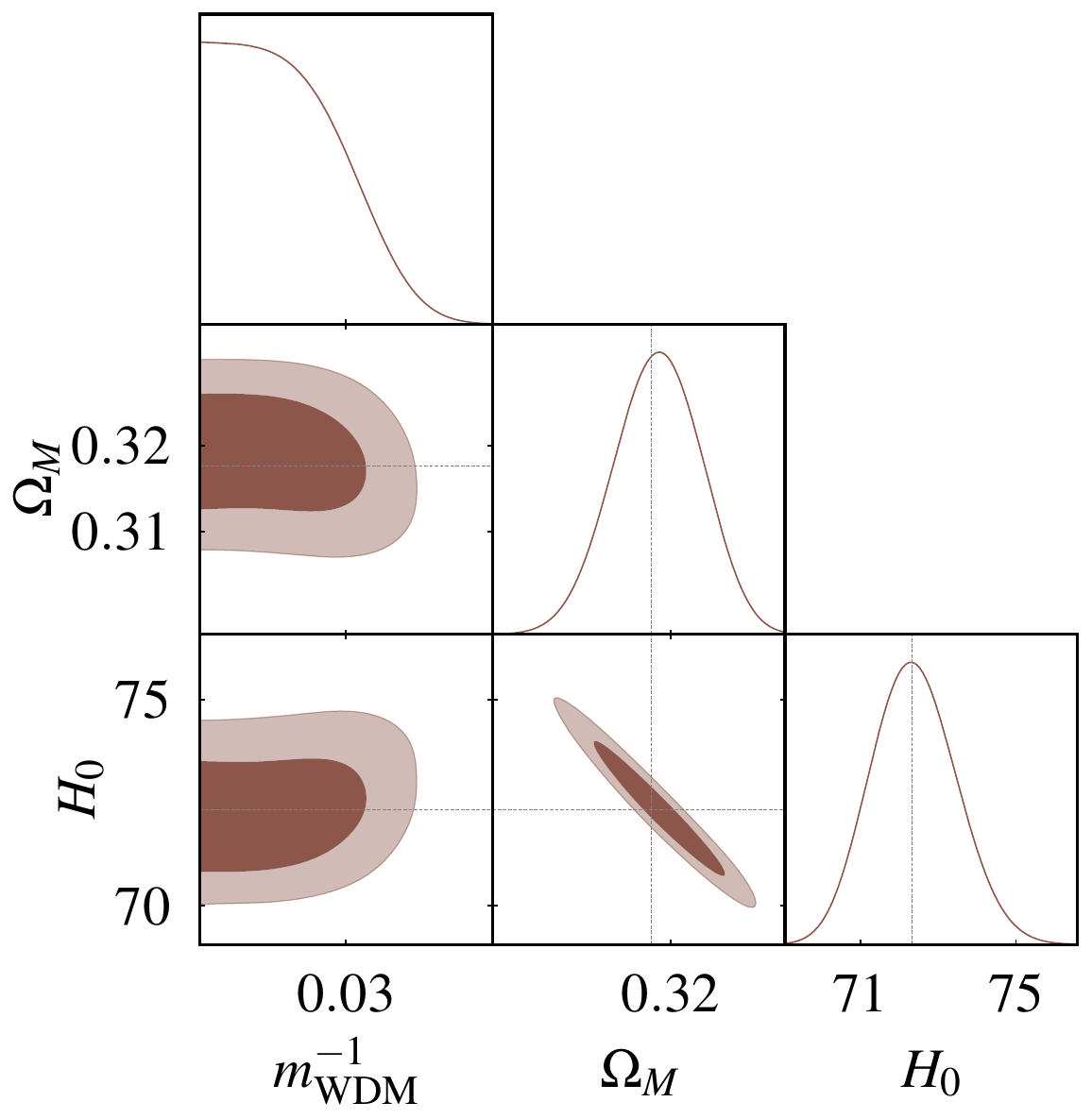}
\includegraphics[width=0.49\columnwidth]{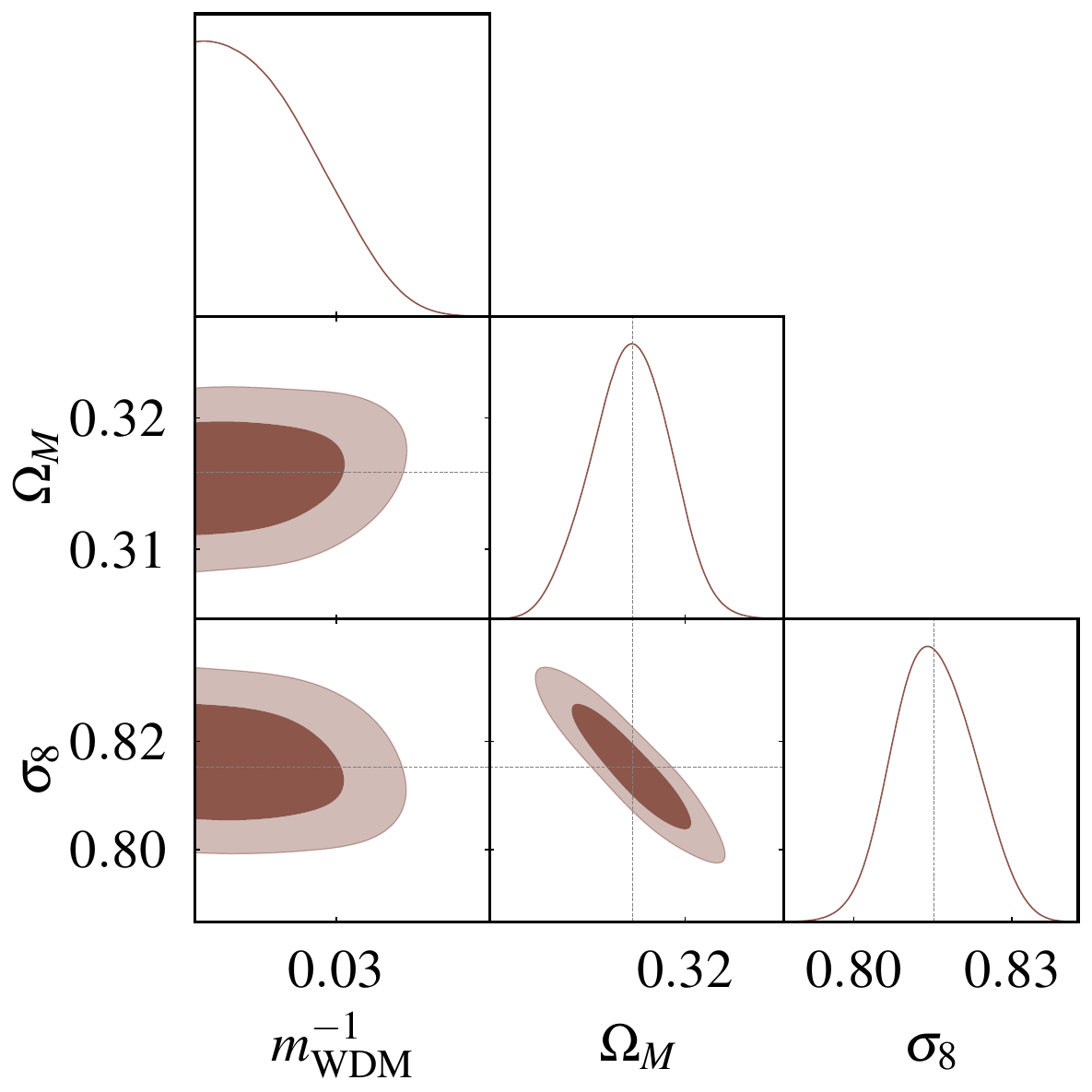}
\caption[Correlations with cosmological parameters]{Joint inference of $\{\mwdm^{-1},\Omega_M,H_0\}$ (\emph{left}) and $\{\mwdm^{-1},\Omega_M,\sigma_8\}$ (\emph{right}), with the remaining cosmological parameters fixed. 
The simulated observations assume CDM; the injected cosmological parameters, which differ between the two panels, are marked by grey lines. Dark and light contours denote the $68\%$ and $95\%$ credible regions.}
\label{fig:cosmo}
\end{figure}

\begin{figure}[h]
\includegraphics[width=0.49\columnwidth]{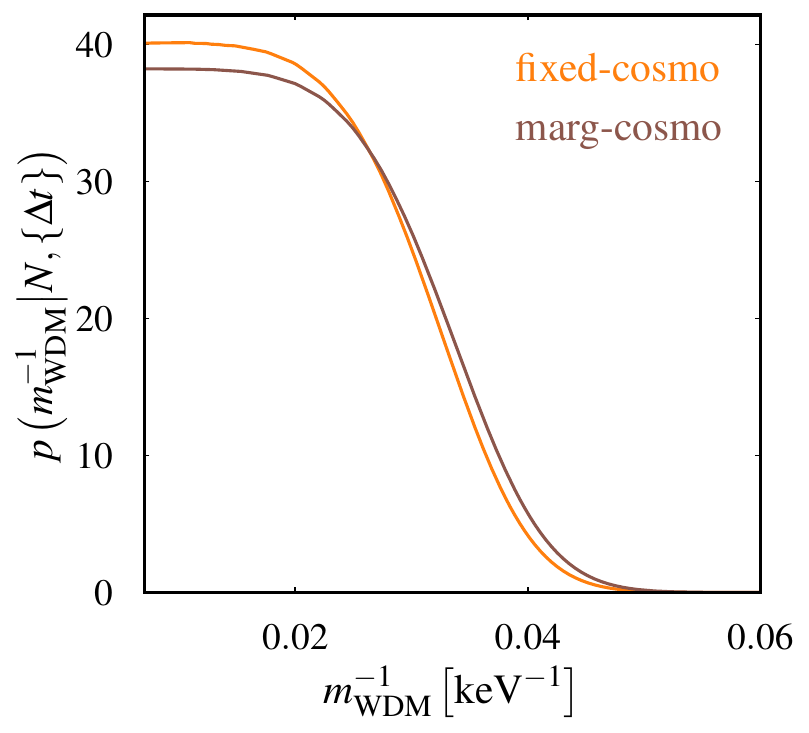}
\includegraphics[width=0.49\columnwidth]{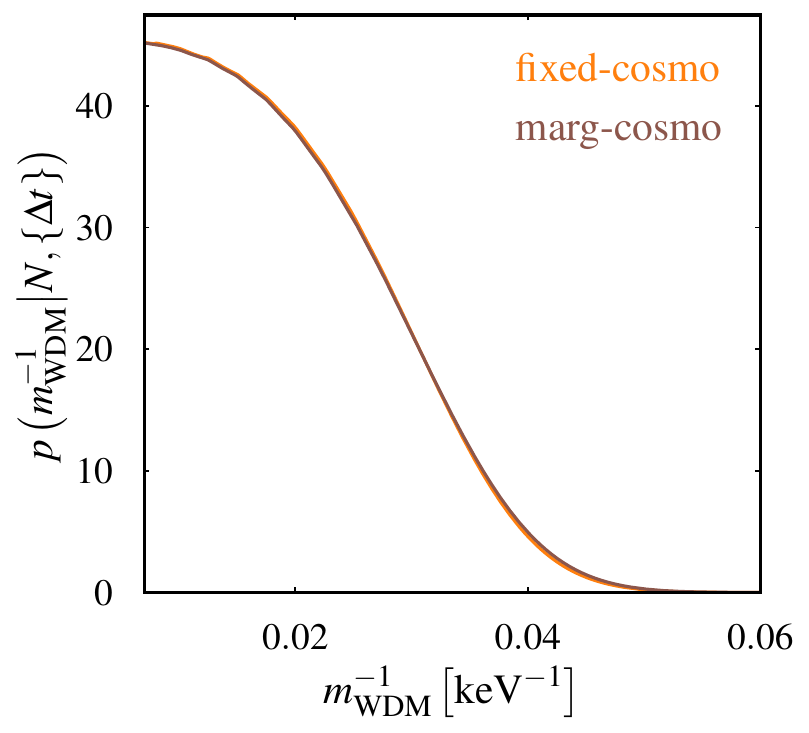}
\caption[Effect of marginalising over cosmological parameters]{Posterior of $\mwdm^{-1}$ with the cosmological parameters fixed to their injected values (orange) or marginalised over (brown). The \emph{left} and \emph{right} panels correspond to the respective analyses in Fig.~\ref{fig:cosmo}.}
\label{fig:cosmo-marg}
\end{figure}

The lensing rate and time-delay distribution also depend on cosmological parameters~\cite{Jana_2023cosmo}. A change in the dark-matter properties could therefore be confused with a change in the cosmological parameters. We test for degeneracies by varying cosmological parameters along with $\mwdm^{-1}$. We perform two three-parameter analyses, varying either $\{\mwdm^{-1},\Omega_M,H_0\}$ or $\{\mwdm^{-1},\Omega_M,\sigma_8\}$. We generate catalogues in CDM and recover them with WDM templates. In both cases the injected cosmological parameters lie within the $95\%$ credible regions, and $\mwdm^{-1}$ shows no appreciable correlation with the cosmological parameters varied here (Fig.~\ref{fig:cosmo}).

This non-degeneracy reflects the different signatures of the parameters: WDM preferentially suppresses the short-delay population, whereas the cosmological parameters modify the distribution more broadly. As a result, marginalising over the selected cosmological parameters causes little degradation in the $\mwdm^{-1}$ posterior (Fig.~\ref{fig:cosmo-marg}). This conclusion is limited to the parameter combinations studied here; a joint analysis including the full cosmological and astrophysical parameter set is left for future work.

\section{Summary and conclusions}
\label{sec:conclusion}

Despite the remarkable success of $\Lambda$CDM on cosmological scales, the microscopic nature of dark matter remains unknown. In particular, no dark-matter particle has yet been detected through nongravitational interactions. This has motivated alternatives to CDM, including WDM, whose primordial velocity dispersion suppresses large-scale structure below a characteristic free-streaming scale. Current and forthcoming electromagnetic observations constrain this model. Future GW observations will provide a complementary probe with different observational and modelling uncertainties.

Next-generation GW observatories are expected to detect millions of compact-binary mergers, of which tens of thousands could be strongly lensed by intervening galaxies and clusters. WDM suppresses the abundance of low-mass haloes, which preferentially produce short lensing time delays. Consequently, both the fraction of strongly lensed events and the time-delay distribution---particularly its short-delay end---carry information about the WDM particle mass. Our earlier work~\cite{Jana2024_wdm} demonstrated the basic feasibility of this approach. Here we have examined the principal sources of systematic uncertainty that will affect its application to future observations.

We infer $\mwdm^{-1}$ by combining the number of detected lensed systems with their time-delay distribution. Assuming CDM as the underlying model, the absence of the characteristic WDM suppression produces an upper limit on $\mwdm^{-1}$, or equivalently a lower limit on $\mwdm$. For our fiducial SIS lens model and a ten-year observation with a BBH detection rate between $5\times10^4$ and $5\times10^5\,\mathrm{yr}^{-1}$, we obtain representative $95\%$ lower limits of $\mwdm\gtrsim16$--$26\,\mathrm{keV}$, with the precise value depending on the source population. These forecasts are substantially stronger than current bounds from electromagnetic observations, although they rely on modelling the lens population down to halo masses of approximately $10^8\,M_\odot$ and out to high redshift.

We examined several astrophysical and modelling uncertainties. Variations among plausible BBH redshift distributions change the inferred limit on $\mwdm^{-1}$ by less than a factor of two, primarily through their effect on the expected number of high-redshift lensed sources. Statistical uncertainties in reconstructing the source distribution from the large unlensed population expected with XG detectors have little effect, although biases in this reconstruction can propagate into the WDM inference. A mismatched HMF can also introduce a significant bias. Pairwise Bayesian model comparisons successfully identify the ``true'' HMF among the prescriptions considered here, providing a diagnostic of substantial model mismatch. However, this approach cannot account for inaccuracies shared by all candidate HMFs. We also explored different prescriptions for mapping halo mass to the velocity dispersion of an SIS lens. Our fiducial prescription yields the tightest constraints, while the alternatives weaken them by 23--38\%. Finally, conservatively restricting the analysis to the halo mass range over which the SIS approximation is reliable weakens the forecast constraints by at most a factor of two.

False associations produced by searches for lensed GW pairs constitute another important source of uncertainty. We modelled the candidate catalogue as a mixture of detected lensed systems and unrelated event pairs, characterised by the search efficiency and false-alarm probability per pair. Contamination weakens the WDM constraint, but for the cases studied here the degradation is comparable to the catalogue-to-catalogue statistical scatter. This conclusion assumes effective values of the efficiency and the false-alarm probability, averaged over the event properties. In a realistic analysis, their dependence on the source parameters, magnifications, time delays, and detector sensitivity must be characterised and included. Since the number of possible event pairs grows quadratically with the total number of detections, controlling the false-alarm probability will be particularly important for XG catalogues.

We also examined the effect of a WDM-dependent central core using an NIS lens model. Within our adopted core-radius prescription, the core preferentially suppresses multiple imaging by low-mass haloes, reducing the optical depth and depleting the short-delay population. This increases the difference between the WDM and CDM predictions and strengthens the forecast constraint. However, this result is strongly model dependent. Primordial phase-space-limited cores are expected to be small for currently allowed thermal-relic masses, while baryonic cooling and feedback can substantially modify the total density profile relevant for strong lensing. The cored-lens result should therefore be regarded as an illustration of lens-profile sensitivity rather than a robust improvement over the SIS forecast.

We also investigated correlations with cosmological parameters. Within the parameter combinations considered, $\mwdm^{-1}$ shows no appreciable correlation with $H_0$, $\Omega_M$, or $\sigma_8$, and marginalising over these parameters produces little degradation in the WDM constraint. This occurs because WDM preferentially modifies the short-delay population, whereas changes in the cosmological parameters affect the time-delay distribution more broadly. A more complete analysis should nevertheless vary the full set of cosmological, source-population, and lens-population parameters simultaneously.

Several limitations remain. In our fiducial model, we have mapped halo mass to velocity dispersion using a simple virial prescription and represented the total lens population by spherical isothermal profiles. This neglects scatter in the mass--velocity-dispersion relation, halo concentration and assembly history, ellipticity, environmental convergence and shear, substructure, and the effects of baryons. It also assumes that the adopted HMF prescriptions can be extrapolated reliably to the low masses and high redshifts relevant to the short-delay population. Improved forecasts will require lens models calibrated against hydrodynamical simulations and electromagnetic observations, with the uncertainties in the HMF and halo--galaxy connection incorporated hierarchically.

We have also assumed that all BBH mergers in the adopted source population are detectable. This is a good first approximation for XG observatories over much of the relevant parameter space, but a realistic analysis must include the detector duty cycle, redshift- and mass-dependent sensitivity, lensing magnification bias, the requirement that multiple images be detected, and the efficiency and purity of the lensing-identification pipeline. These effects are particularly important when extending the method to planned upgrades of current detectors~\cite{Post_05,Voyager_whitepaper_2023,Voyager_2020} and are being investigated in~\cite{Maity_WDM_nearfuture,Jana_InPrep}.

Strongly lensed GWs offer a statistically powerful and independent probe of small-scale structure. Their principal advantages are the precise measurement of the lensing time delays, the absence of extinction in the GW signal, and a selection function that can be accurately quantified through injection campaigns. These advantages do not eliminate uncertainties in the source population, lens population, or event classification, but our results indicate that the most important effects can be modelled, constrained, or diagnosed using the GW data themselves. With improved lens modelling and realistic detector selection functions, future lensed-GW catalogues could provide constraints on thermal-relic WDM that are competitive with---and potentially substantially stronger than---those obtained from electromagnetic observations.

\section{Acknowledgements}

We thank Juno C. L. Chan for a careful review of the manuscript and useful comments. We also thank Jay Wadekar, Otto Akseli Hannuksela and the members of the ICTS Astrophysics \& Relativity group for useful discussions, and Steven Murray for assistance with the HMFcalc package. We acknowledge support of the Department of Atomic Energy, Government of India, under project nos. RTI4019 and RTI4013. SJ acknowledges grants from the Research Grants Council of Hong Kong (Project Nos. CUHK 14304622, 14307923 and 14307724) as well as the Postdoctoral Fellowship Scheme. SJK’s work was supported by a grant from the Simons Foundation (677895,  R.G.).  PA’s research was supported by the Canadian Institute for Advanced Research through the CIFAR Azrieli Global Scholars program.   {TV acknowledges support from NSF grants 2012086 and 2309360, the Alfred P. Sloan Foundation through grant number FG-2023-20470, the BSF through award number 2022136, and the Hellman Family Faculty Fellowship.} All computations were performed with the aid of the Alice computing cluster at the International Centre for Theoretical Sciences, Tata Institute of Fundamental Research.

This work used large language models, including Claude (Anthropic), ChatGPT (OpenAI) and Cursor (Anysphere) to assist with coding and manuscript editing. All AI-assisted text and code were reviewed and supervised by the authors, who take full responsibility for the scientific content, analyses, interpretation, and conclusions presented in this work.

\bibliography{references}

\end{document}